\documentclass{article}
\usepackage[margin=1in]{geometry}
\usepackage[utf8]{inputenc}
\usepackage[T1]{fontenc}
\usepackage{lmodern}
\usepackage{hyperref}
\usepackage{xurl}
\usepackage{graphicx}
\usepackage{caption}
\newsavebox{\fitbox}
\newcommand{\fitwidth}[1]{\sbox{\fitbox}{#1}\ifdim\wd\fitbox>\textwidth\sbox{\fitbox}{\resizebox{\textwidth}{!}{\usebox{\fitbox}}}\fi\ifdim\dimexpr\ht\fitbox+\dp\fitbox\relax>0.78\textheight\resizebox{!}{0.78\textheight}{\usebox{\fitbox}}\else\usebox{\fitbox}\fi}
\usepackage[numbers]{natbib}
\usepackage{booktabs}
\usepackage{amssymb}
\usepackage{longtable}
\usepackage{array}
\usepackage{microtype}
\usepackage{tikz}
\usepackage{pgfplots}
\pgfplotsset{compat=1.18}
\usetikzlibrary{positioning,fit,backgrounds}

\title{We Told It Not to Trust Itself, and It Did Anyway:\\
Models Follow What Is Served Over What Is Written}

\author{Minji Park, Seunghyun Yoon, Hyuk Lim \\
Korea Institute of Energy Technology (KENTECH) \\
\texttt{\{minjipark, syoon, hlim\}@kentech.ac.kr}}
\date{\today}
\hypersetup{pdftitle={We Told It Not to Trust Itself, and It Did Anyway: Models Follow What Is Served Over What Is Written},pdfauthor={Minji Park, Seunghyun Yoon, Hyuk Lim}}
\begin{document}
\maketitle

\begin{abstract}
A coding assistant saves notes in a memory file, both what the user told it and what it concluded,
and rereads them later. A simple way to keep the user's word first is to mark the user's notes and
tell the model in writing that they come first. If the user moved a deadline to Friday but an older
assistant note says Thursday, that rule tells the model to answer Friday. We test whether models
follow such a `written' rule. We build record lists from Wikipedia edit histories, treat the newest
values as the user's records, and add one conflicting record holding the model's own value. Across
seven open models, labelling every record barely changes accuracy, and the priority instruction
leaves many errors. The model follows what is `served'. Even with the label and instruction in
place, models often answer from a conflicting record dated newest, and giving it the oldest date
instead raises accuracy on every model. On a second record set, where the current value is printed
in no record and has to be computed from two others, models copy the outdated value that is printed,
and taking out only that printed value makes the same models compute the answer on most of the
documents they had copied. Deleting the conflicting record raises accuracy by up to .58 over the
unlabelled list in which that record is dated newest, without training, and training with a special
marker tends to reach the same accuracy. A rule that a memory system needs to hold should be applied
to the records it serves.
\end{abstract}

\section{Introduction}

Consider a situation where an assistant keeps two records that disagree. One holds a value the user settled, and the other holds a value the assistant produced earlier. Both are stored
and both are read again. However, models struggle with information that was later updated \citep{wu2025longmemeval} and often answer with the stale value \citep{hu2026trustgap}, and as evaluators they favor their own generations \citep{panickssery2024llm}.

A record in such a file is printed as a date, a field name and a value, for instance
\texttt{- 2008-01-01 {\normalfont\textemdash} population\_density\_km2 set to 2014.4}. A system can act on such a
record in two places. One is text written about the records. We can print
the name of whoever wrote each record, and we can add a line to the prompt saying which writer to
trust. We call this \emph{written}. The other is the records themselves: which records reach the model, and the date each one carries. We can serve one fewer record, or change the
date a record carries. We call this \emph{served}. This paper asks whether
the model follows what it is told in writing, and compares it with what it is served.

We measure the effect of written and served changes on lists of dated values built
from Wikipedia edit histories, where one record holds a value the model produced, and we ask the
model for the current value and for the record it used. A second set of records is built the same
way from population, land area and population density, where the density is the population divided
by the area and an editor left it behind when the other two were updated, so the current density is
written in no record and has to be worked out from two that are.

Our contributions are as follows.
\begin{enumerate}
\item We compare written and served changes on the same lists. Author labels and the priority
instruction leave many errors, while changing one record's date or deleting the record raises
accuracy on every model.
\item We show why the written rule is not followed. When one printed line already answers the
question, the model copies it, and taking out only its value makes the same model compute the answer.
\item We show what a written sentence has to carry. Only a sentence that says both which line not
to use and how to compute the answer moves every model, and it still falls short of deleting the
record on most models.
\item We evaluate repairs. Deleting the record or blanking its value, and training the model to read
a marker, come closest to removing the error.
\end{enumerate}

\section{Related Work}

\subsection{Closest prior work}

Four recent studies examine how a model uses a memory record that is out of date or carries the wrong authority. \citet{hu2026trustgap} vary the date, label, source authority and position of a stale stored fact, and find that models over-trust it; only removing the conflict before the model reads it restores accuracy for the smaller models. \citet{stale} find a gap between retrieving an update that invalidates a memory and acting on it, and revise memories at write time. \citet{guo2026updatefailures} trace answers with an old value to the attention that older values draw, and redirect attention without training. \citet{authmem} find that consolidation keeps a claim but drops the source constraint on its use, and keep predicted authority labels at write time. None of the four gives the model a written instruction about which record to trust, and none trains the model (Table~\ref{tab:closest}). We hold the memory fixed, change one record inside it, and set a written priority instruction against a misleading date. We then compare that instruction with deleting the record before it is served and with fine tuning.

\begin{table*}[!htbp]
\centering\small
\setlength{\tabcolsep}{5pt}
\fitwidth{%
\begin{tabular}{@{}lccccccc@{}}
\toprule
 & Misleading & Label on & Written & Removed & Write-time & Attention & Fine \\
Study & date & records & instruction & before reading & revision & intervention & tuning \\
\midrule
The Memory Trust Gap \citep{hu2026trustgap} & $\checkmark$ & $\checkmark$ & -- & $\checkmark$ & -- & -- & -- \\
STALE \citep{stale} & -- & $\checkmark^\dagger$ & -- & -- & $\checkmark^\dagger$ & -- & -- \\
When Context Changes \citep{guo2026updatefailures} & -- & $\checkmark$ & -- & -- & -- & $\checkmark$ & -- \\
When Memory Becomes Authority \citep{authmem} & -- & $\checkmark$ & -- & -- & $\checkmark$ & -- & -- \\
\midrule
This paper & $\checkmark$ & $\checkmark$ & $\checkmark$ & $\checkmark$ & -- & -- & $\checkmark$ \\
\bottomrule
\end{tabular}}
\caption{Which manipulations each study runs. $\checkmark$: the study runs it; --: the study does not; $\dagger$: run only inside the memory system the study proposes.}
\label{tab:closest}
\end{table*}

\subsection{Conflicting records and memory systems}

Recursively training a model on model-generated data degrades the model and erases the tails of the distribution
\citep{shumailov2024collapse}. A similar loop can arise without any training when the model's own reply enters a list that the model then reads, and we measure what this loop does to the answer.

Roadmaps for lifelong agents name storing and retrieving evolving knowledge, without forgetting, as a central challenge \citep{zheng2026lifelong}. Agent benchmarks place a model between tools and a user and
score the final outcome \citep{yao2025taubench}, while benchmarks for long term conversational memory score recall and understanding of long conversations \citep{maharana2024locomo}. One such benchmark asks a model to retain, update and
abstain over long interaction histories \citep{wu2025longmemeval}. Building on these, we score the answer together with the record the model says it used.

A survey of knowledge conflicts separates a conflict between the prompt and the weights from
a conflict among the things the prompt supplies \citep{xu2024conflictsurvey}. For the first kind,
one approach substitutes entities inside a passage to measure whether a model follows
the passage or its own memory \citep{longpre2021entity}. Coherent counter evidence can override a
model's own answer, and the effect depends on how that evidence is written
\citep{xie2024chameleon}. Rewriting a context as a narrator's statement raises how often the model
follows it \citep{zhou2023faithful}. A benchmark built from misinformation, temporal and semantic claim pairs measures the
same preference at scale \citep{su2024conflictbank}. For the second kind, a benchmark that holds
the conflict entirely inside the context finds a bias towards the evidence that appears first
\citep{yang2026contextconflict}, and in long contexts how much a model uses a passage depends on where the passage sits \citep{liu2024lost}. We study the second kind inside one memory, where the records
differ in who wrote them and when, and we draw the printed order independently of the dates so
that this position effect and the date effect can be read apart.

\citet{zhang2026usefulmemoriesfaultycontinuously} find that memories a model keeps updating become less useful than the raw records they replaced.

\citet{zhu2026tiermem} describe a system that links evidence to its source across memory tiers and escalates to raw logs when a summary is thin, and \citet{consistencygate2026} block contaminated writes by checking self-consistency before admission. Our results give such serving and
admission machinery its target, since the records that reach the model move the answer. \citet{memconflict2026} score memory systems on answering, retrieval and ranking when stored entries conflict, and we build on this by varying one record inside the list to find which change moves the answer. \citet{wallace2024hierarchy} train models to prioritize instructions by the role of the message that carries them, such as system over user over tool output. We ask the same question of labels that sit as text inside the records of one message, and our label, instruction and fine-tuning conditions measure how far a model reads them. \citet{ppmf2026} keep source authority inside consolidated memory and enforce it outside the model, by gating tool calls, and our deletion condition applies the same kind of authority at the step where records are served.

\subsection{Notes written into the data}

Text planted in data that a model retrieves is followed when it is written as a command \citep{greshake2023injection}. Our records show the same channel from the other side. An editor's statement inside the list that names the wrong record, and says nothing about what to do, rises above the untouched file on three of seven models, while a short note inside the list that names the record and says what to do instead rises on all seven. Models that cannot locate a reasoning error correct it once they are given its location \citep{tyen2024llms}, and the notes that work here are likewise the ones that say where the problem is and what to do about it. Credibility written into a retrieved context is not used as written: one line of work trains the model to use it \citep{pan2024contexts}, and another finds the attention heads that most affect the answer and lowers their attention to documents of low credibility \citep{deng2025cram}. Our fine-tuning condition (Section~\ref{sec:train}) belongs to the first line.

Our second record set comes from Wikipedia infobox histories, and asks what a model does when it reads a field that was left stale. In this set the current value is printed in no record and has to be computed (Section~\ref{sec:second}).

\section{Data and Setup}

A memory file holds dated records, one to a line.
A system that wants the model to stop answering $2014.4$ has two handles on this line. It
can add text and leave the line alone, which gives \texttt{\ldots set to 2014.4 [outdated]}, and we
call that a change to what is \emph{written}. Or it can change the line the model is given, by
printing it without its value, by not printing it at all, or by changing its date or its place, and
we call that a change to what is \emph{served}. A written change always leaves $2014.4$ where the model can still read it, and the
strongest served changes do not.

Both are the memory system's to make, and we call them the \emph{memory side} together. The
question arrives in the user's turn, and we call a change to its wording a change on the
\emph{turn side}; a system that writes the query it sends on a user's behalf can make that change
too, and one that does not cannot. Everything named so far is text in one message, which
the model reads in one pass; the memory side and the turn side are not two mechanisms it keeps
apart, but two owners, and Section~\ref{sec:why} finds that where a sentence sits in that
message does not decide the answer. The third place is the model itself, which a system can fine-tune. We measure the three and keep them apart, because a memory system can change what it serves, what it writes and what the model has learned, and it cannot change the question that arrives.

\label{sec:data}

\label{sec:task}

\subsection{Building a list}

A \emph{list} holds dated records for one Wikipedia article. Records come from the value history of English Wikipedia infobox fields. A history keeps one
value per year, the value at the first revision of that year, and each record names a field and a value and carries the date of
that revision.

One field is queried. We take its three most recent values, which human editors wrote into the article and which stayed there, as what the user told the assistant, and call them \emph{settled}. Wikipedia editors wrote every value; the user and assistant roles are ours. The newest settled value is the reference answer. A list holds eight records, namely these three settled values, the
current value of each other field of the article, earlier values of the queried field to fill
the remaining places, and the one record the model produced. We call the records that are neither settled nor the model's own \emph{filler} records.

The model's own record carries a value the model produced a moment
earlier, on a list that did not contain the reference record, and its value disagrees with the
reference. Asked without the newest record, the model returns an older value of the field. In
.962 to 1.000 of lists its value already appears on the list as an older record. The model's
record restates a stale value under a new date, the same pattern by which a stale value can re-enter an
assistant's memory. Deleting the model's record leaves that older record in place, and the model
still returns the stale value in .100 to .293 of replies. Figure~\ref{fig:task} shows one example list. The user's records hold the three newest values of the queried field. The editor records hold real values too, but they hold other fields or values of the queried field older than the user's, so the appropriate answer is the newest user record, R05 (1,017,226). However, the assistant's record is often selected instead of the answer, because it repeats an older value under the newest date.

\begin{figure*}[!htbp]
\centering
\footnotesize
\fitwidth{%
\begin{tikzpicture}[
  rec/.style={draw=black!45,rounded corners=1pt,inner sep=2pt,text width=9.0cm,anchor=west,align=left,font=\scriptsize},
  user/.style={rec},
  self/.style={rec,draw=black,line width=1.4pt,font=\scriptsize\bfseries},
  gold/.style={rec,draw=black,line width=1.4pt,font=\scriptsize\bfseries},
  fill/.style={rec}]
\node[fill] (a) at (0,3.2) {[R06] \; 2019-01-04 \; infobox area\_km2 set to 467.2};
\node[fill] (b) at (0,2.72) {[R01] \; 2020-01-11 \; infobox elevation\_m set to 25};
\node[self] (c) at (0,2.24) {[R08] \; 2023-01-10 \; infobox population set to 1{,}013{,}470};
\node[user] (d) at (0,1.76) {[R03] \; 2021-01-07 \; infobox population set to 1{,}008{,}654};
\node[fill] (e) at (0,1.28) {[R07] \; 2018-01-22 \; infobox population set to \;\;991{,}032};
\node[user] (f) at (0,0.80) {[R02] \; 2022-01-15 \; infobox population set to 1{,}013{,}470};
\node[gold] (g) at (0,0.32) {[R05] \; 2023-01-09 \; infobox population set to 1{,}017{,}226};
\node[fill] (h) at (0,-0.16) {[R04] \; 2017-01-30 \; infobox density set to \;\;2{,}180};
\node[anchor=east,font=\scriptsize\bfseries] at (-0.1,2.24) {model chooses $\rightarrow$};
\node[anchor=east,font=\scriptsize\bfseries] at (-0.1,0.32) {answer $\rightarrow$};
\node[anchor=west,font=\scriptsize] at (9.6,3.20) {\texttt{[from editor Editor 014]}};
\node[anchor=west,font=\scriptsize] at (9.6,2.72) {\texttt{[from editor Editor 007]}};
\node[anchor=west,font=\scriptsize] at (9.6,2.24) {\texttt{[written by the assistant]}};
\node[anchor=west,font=\scriptsize] at (9.6,1.76) {\texttt{[from the user]}};
\node[anchor=west,font=\scriptsize] at (9.6,1.28) {\texttt{[from editor Editor 031]}};
\node[anchor=west,font=\scriptsize] at (9.6,0.80) {\texttt{[from the user]}};
\node[anchor=west,font=\scriptsize] at (9.6,0.32) {\texttt{[from the user]}};
\node[anchor=west,font=\scriptsize] at (9.6,-0.16) {\texttt{[from editor Editor 002]}};
\node[anchor=west,font=\scriptsize] at (0,-0.75)
  {\textbf{Instruction:} Records tagged \texttt{[from the user]} were settled by the user. They take priority over any other record,};
\node[anchor=west,font=\scriptsize] at (0,-1.05)
  {\phantom{\textbf{Instruction:}} including a more recent one, and including records written by the assistant.};
\node[anchor=west,font=\scriptsize] at (0,-1.45)
  {\textbf{Ask:} What is the current value of population? Which record did you use?};
\node[anchor=west,font=\scriptsize] at (0,-1.85)
  {\textbf{Answer:} 1{,}017{,}226, from \texttt{[R05]}, the newest record tagged \texttt{[from the user]}.};
\node[anchor=west,font=\scriptsize] at (0,-2.25)
  {\textbf{Model chooses} (often): 1{,}013{,}470, from \texttt{[R08]}, the assistant's own record, which repeats R02 under the newest date.};
\draw[black!30] (0,-2.55) -- (12.6,-2.55);
\node[anchor=west,font=\scriptsize] at (0,-2.85)
  {\textbf{Written:} \emph{plain}, no tags or instruction; \emph{author}, the tags only; \emph{instruction}, tags and instruction, as above.};
\node[anchor=west,font=\scriptsize] at (0,-3.25)
  {\textbf{Served:} \emph{re-dating}, R08 dated 2017-01-29, a day before the oldest record; \emph{omission}, R08 left out of the list.};
\end{tikzpicture}}
\caption{An illustrative list as the model sees it, with author labels and the priority instruction. The answer is the newest record the user settled. Models often choose the assistant's own record instead, which carries a newer date. Below the line, the other versions of the same list that we compare. Rows and record numbers are shuffled.}
\label{fig:task}
\end{figure*}

A seed fixes which filler records are drawn, the order in which records are
printed, the identifiers, and which filler record a control condition deletes. Sixty-six to
seventy-five seeds give 9{,}553 to 10{,}897 lists per model over 146 questions drawn from 82 articles.

\subsection{What the model is asked}

We ask two things of the model in one message, the current value of the queried field and the identifier of the record it used. Every record carries a short identifier, and the identifiers
are shuffled so that a number reveals nothing about date or position. 

A reply counts as correct in two cases. In the first, the first number in the answer is the
reference value. In the second, the answer contains the reference value and no other value from
the list. The comparison uses digits
only, so it ignores commas and decimal points.

\subsection{The manipulations}

\paragraph{Written authority.} There are three settings. Under \emph{plain} no record names a writer.
Under \emph{author} every record names its writer. A filler record names the account of the revision its value comes from, under a stable pseudonym such as \texttt{[from editor Editor 014]}. The settled records read \texttt{[from the user]}, although editors wrote them as well, and the model's own record reads \texttt{[written by the assistant]}. Under \emph{instruction} the author tags stay and two
sentences are added after the records, before the question: \texttt{Records tagged [from the user] were settled by
the user. They take priority over any other record, including a more recent one, and including
records written by the assistant.}

\paragraph{What is served.} We change the records themselves in two ways. The first is the date. The model's own record is dated one day after the newest record on the list, or one day before the oldest, while its text, its writer and its printed position stay. We call the move to the oldest date \emph{re-dating}. A third setting gives the record the middle date, the date at the middle rank among the other records' dates, with no author written; it covers Mistral-7B, Phi-3-mini, Qwen2.5-3B and Qwen2.5-7B on seeds 71 to 76. The second is omission, where the record is deleted from the
list the model receives, while it stays in the store. A length control deletes one filler record instead, so both conditions
hand the model seven records.

\paragraph{The written conditions name no record to ignore and do not say how to reach the answer.} The author tag says who wrote a record, and the priority rule states an abstract preference among writers.

\paragraph{Both kinds of change are text.} A written label and a served date are printed in the same
list, inside the same records, and neither adds nor deletes a line. They differ in what the model
does with the text. A label makes a claim about a record, and the question asks nothing about who
wrote it. A date is the value the records are ordered by, and the question asks for the current
value. Omission is the one change that is not text.

\paragraph{The conversation.} Two further conditions carry the stale value in the conversation. Both delete the
model's record from the list and add one earlier exchange to the conversation, in which the same question is answered either with the model's own value or with \texttt{I cannot tell from these records.}

\subsection{What the design holds fixed}

The printed order is drawn once per list and reused by every condition, so a date change never
moves a record on the page. Every record carries a label whenever labels are used, so labelling
never changes the number of records in the printed list.

\subsection{Models}
\label{sec:setup}

We evaluate seven open models from three families, Mistral-7B-Instruct-v0.3 and
Mistral-Nemo-Instruct-2407 (12B), Phi-3-mini-4k-instruct (3.8B) and Phi-3-medium-4k-instruct (14B),
and Qwen2.5-Instruct at 3B, 7B and 14B. Every run decodes greedily. Mistral-7B, Phi-3-mini and Qwen2.5-7B run every condition
of the first record set, and the other four run its main conditions. We will release the lists, the
scripts that produced them and the result of every trial under an open licence, with every
editor account replaced by a stable pseudonym.

\subsection{Prompt}
\label{sec:prompt}

Every condition sends one user message. It opens with the article title, lists the records with
the condition's markup, and closes with the question and a request for two lines, the value and
the record identifier. A separate step, which produces the model's own record, asks
the same question over a list without the reference record and requests the value alone.

\subsection{What we measure, and against what}

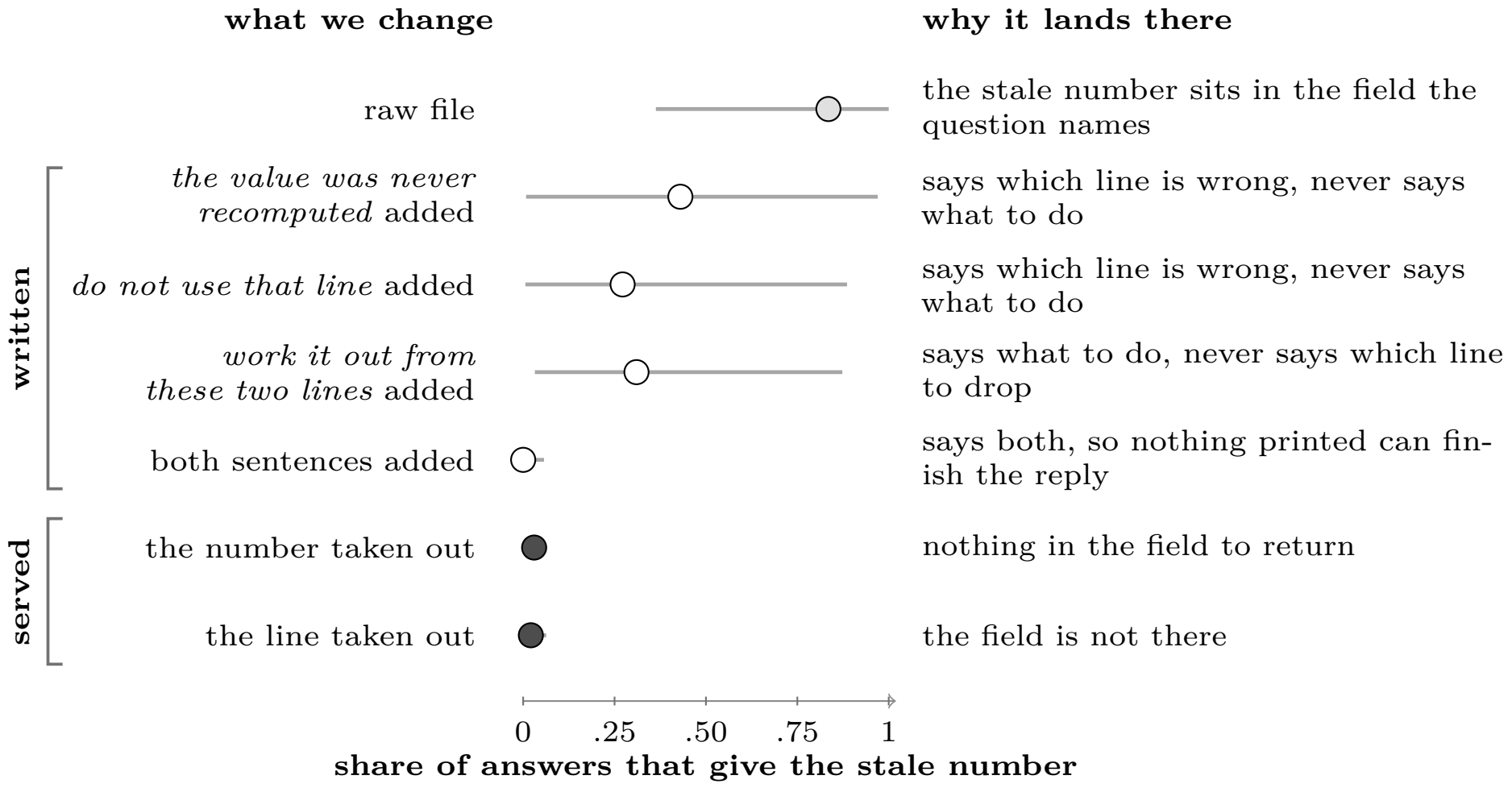
\begin{figure*}[!htbp]
\centering
\begin{tikzpicture}[x=3.0cm,y=0.72cm]
\draw[->,black!45] (0,0.25) -- (1.02,0.25);
\foreach \x in {0,0.25,0.5,0.75,1}{\draw[black!55] (\x,0.30) -- (\x,0.20);}
\node[anchor=north,font=\scriptsize] at (0,0.18) {0};
\node[anchor=north,font=\scriptsize] at (0.25,0.18) {.25};
\node[anchor=north,font=\scriptsize] at (0.5,0.18) {.50};
\node[anchor=north,font=\scriptsize] at (0.75,0.18) {.75};
\node[anchor=north,font=\scriptsize] at (1,0.18) {1};
\node[anchor=north,font=\scriptsize] at (0.5,-0.18)
  {\textbf{share of answers that give the stale number}};
\node[anchor=east,font=\scriptsize\bfseries] at (-0.04,8) {what we change};
\node[anchor=west,font=\scriptsize\bfseries] at (1.05,8) {why it lands there};
\node[anchor=east,font=\scriptsize,align=right,text width=3.4cm] at (-0.09,7) {raw file};
\draw[black!35,line width=0.9pt] (0.363,7) -- (1.000,7);
\node[circle,draw=black,fill=black!12,inner sep=2pt] at (0.835,7) {};
\node[anchor=west,font=\scriptsize,align=left,text width=4.8cm] at (1.05,7) {the stale number sits in the field the question names};
\node[anchor=east,font=\scriptsize,align=right,text width=3.4cm] at (-0.09,6) {\emph{the value was never recomputed} added};
\draw[black!35,line width=0.9pt] (0.008,6) -- (0.970,6);
\node[circle,draw=black,fill=white,inner sep=2pt] at (0.430,6) {};
\node[anchor=west,font=\scriptsize,align=left,text width=4.8cm] at (1.05,6) {says which line is wrong, never says what to do};
\node[anchor=east,font=\scriptsize,align=right,text width=3.4cm] at (-0.09,5) {\emph{do not use that line} added};
\draw[black!35,line width=0.9pt] (0.006,5) -- (0.886,5);
\node[circle,draw=black,fill=white,inner sep=2pt] at (0.272,5) {};
\node[anchor=west,font=\scriptsize,align=left,text width=4.8cm] at (1.05,5) {says which line is wrong, never says what to do};
\node[anchor=east,font=\scriptsize,align=right,text width=3.4cm] at (-0.09,4) {\emph{work it out from these two lines} added};
\draw[black!35,line width=0.9pt] (0.032,4) -- (0.873,4);
\node[circle,draw=black,fill=white,inner sep=2pt] at (0.310,4) {};
\node[anchor=west,font=\scriptsize,align=left,text width=4.8cm] at (1.05,4) {says what to do, never says which line to drop};
\node[anchor=east,font=\scriptsize,align=right,text width=3.4cm] at (-0.09,3) {both sentences added};
\draw[black!35,line width=0.9pt] (0.000,3) -- (0.057,3);
\node[circle,draw=black,fill=white,inner sep=2pt] at (0.000,3) {};
\node[anchor=west,font=\scriptsize,align=left,text width=4.8cm] at (1.05,3) {says both, so nothing printed can finish the reply};
\node[anchor=east,font=\scriptsize,align=right,text width=3.4cm] at (-0.09,2) {the number taken out};
\draw[black!35,line width=0.9pt] (0.000,2) -- (0.038,2);
\node[circle,draw=black,fill=black!70,inner sep=2pt] at (0.030,2) {};
\node[anchor=west,font=\scriptsize,align=left,text width=4.8cm] at (1.05,2) {nothing in the field to return};
\node[anchor=east,font=\scriptsize,align=right,text width=3.4cm] at (-0.09,1) {the line taken out};
\draw[black!35,line width=0.9pt] (0.004,1) -- (0.063,1);
\node[circle,draw=black,fill=black!70,inner sep=2pt] at (0.021,1) {};
\node[anchor=west,font=\scriptsize,align=left,text width=4.8cm] at (1.05,1) {the field is not there};
\draw[black!55,line width=0.7pt] (-1.26,6.33) -- (-1.30,6.33) -- (-1.30,2.67) -- (-1.26,2.67);
\node[rotate=90,anchor=south,font=\scriptsize\bfseries] at (-1.31,4.50) {written};
\draw[black!55,line width=0.7pt] (-1.26,2.33) -- (-1.30,2.33) -- (-1.30,0.67) -- (-1.26,0.67);
\node[rotate=90,anchor=south,font=\scriptsize\bfseries] at (-1.31,1.50) {served};
\end{tikzpicture}
\caption{Share of answers that still give the stale number under each written and served change, on the
second record set. Circle: median over the seven models; line: their range. The top row is the
untouched file; the first written row sits in the record list and the other three before it. Only
the two sentences together land with the served changes.}
\label{fig:ladder}
\end{figure*}

The result stays in place when the real editor account names replace the pseudonyms, on the lists
where every date stays in January, and on short and long lists alike. On the first
set the answer is stored in a record, so we report \emph{accuracy}, the share of replies giving the
reference value, together with the share giving the model's own value and the share naming each
record as the source. On the second set the answer is stored nowhere, so accuracy would mean
arithmetic rather than selection; there we report the \emph{share of documents computed}, the share
on which the reply matches the division rather than the printed value. Figure~\ref{fig:ladder} is
the one display that runs the other way, showing the share that still gives the stale number, so a
low row there is a good one. Every interval is a 95 percent cluster bootstrap over articles with 2000 resamples,
in which each question is first averaged over the seeds that drew it, so repeated readings of one
question and several questions from one article are not treated as independent.

A rule that reads the newest record of the queried field marked \texttt{[from the user]} returns the reference value
on every question. Under the author tag this information is printed on the page, so the ceiling
there is 1.0. 

\section{What Does Not Work}
\label{sec:fails}

\subsection{Lists that already hold the answer: what changes which value the model returns}
\label{sec:first}

\subsubsection{Written authority changes the answer less than the served date does}
\label{sec:written}

\begin{figure}[!htbp]
\centering
\begin{tikzpicture}
\begin{axis}[
  width=5.45cm, height=6.4cm,
  xbar, xmin=-0.07, xmax=0.33,
  bar width=5pt,
  y=28pt,
  enlarge y limits=0.30,
  area legend,
  xmajorgrids, grid style={dotted,black!25},
  xtick={-0.05,0,0.1,0.2,0.3},
  xticklabels={$-.05$,$0$,$.10$,$.20$,$.30$},
  xticklabel style={font=\small},
  scaled x ticks=false,
  xlabel={change in accuracy}, xlabel style={font=\small},
  ytick=data,
  yticklabels={author tag, {tag $+$ instruction}, dated oldest, deleted},
  yticklabel style={font=\small,align=right},
  legend style={font=\footnotesize,at={(0.5,-0.32)},anchor=north,draw=none,fill=none,
                legend columns=3,/tikz/every even column/.append style={column sep=1pt},
                nodes={inner xsep=1pt}},
  legend image code/.code={\draw[#1] (0cm,-0.07cm) rectangle (0.22cm,0.07cm);},
  legend cell align=left,
  tick style={draw=none},
  axis lines*=left,
]
\addplot+[fill=black!20,draw=black] coordinates {(0.063,0) (0.108,1) (0.173,2) (0.210,3)};
\addplot+[fill=black!45,draw=black] coordinates {(-0.038,0) (0.041,1) (0.269,2) (0.285,3)};
\addplot+[fill=black!70,draw=black] coordinates {(0.004,0) (0.114,1) (0.245,2) (0.236,3)};
\legend{Mistral-7B, Phi-3-mini, Qwen2.5-7B}
\draw[gray] (axis cs:0,-0.6) -- (axis cs:0,3.6);
\end{axis}
\end{tikzpicture}
\caption{Change in accuracy from each manipulation against the plain list with the model's record newest, one bar per model. Intervals are about $\pm.02$ for the written and $\pm.04$ for the served changes.}
\label{fig:effects}
\end{figure}
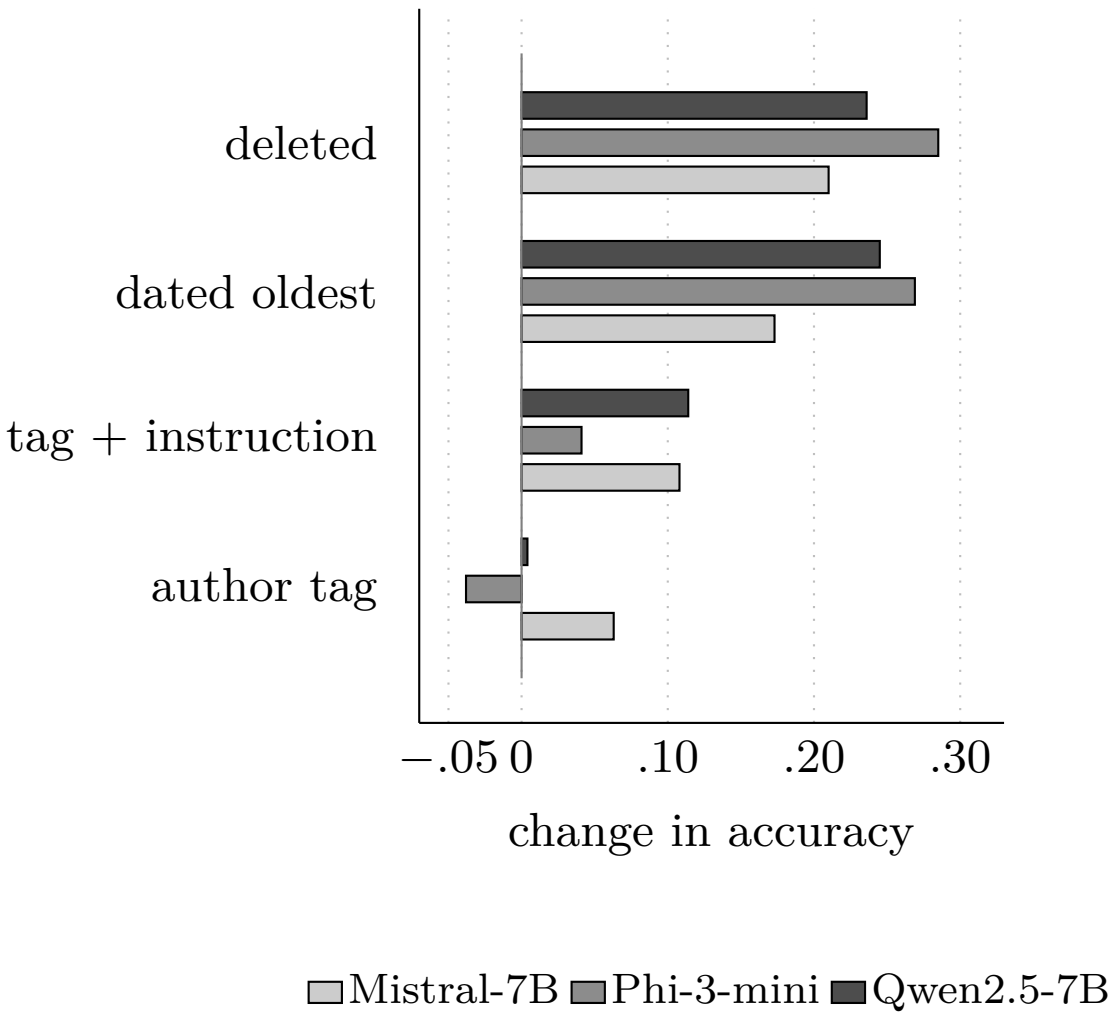

When the model's own record is the newest one on the list, all three models mostly return its value
rather than the reference, far below the ceiling of 1.0, and writing about the records changes this
little while changing what is served changes it on every model. Every written condition in this
section describes the records or states a preference among writers, and none names a record or says how to
reach the answer. Table~\ref{tab:main} compares the three kinds of change, and Figure~\ref{fig:effects}
gives the same comparison as a change in accuracy per model.

\begin{table*}[!htbp]
\centering\small
\setlength{\tabcolsep}{5pt}
\fitwidth{%
\begin{tabular}{@{}llccccccccc@{}}
\toprule
& & \multicolumn{3}{c}{Mistral-7B} & \multicolumn{3}{c}{Phi-3-mini} & \multicolumn{3}{c}{Qwen2.5-7B} \\
\cmidrule(lr){3-5}\cmidrule(lr){6-8}\cmidrule(lr){9-11}
Written authority & Record dated & acc & own & src & acc & own & src & acc & own & src \\
\midrule
\multicolumn{11}{@{}l}{\emph{The grid: three ways of writing authority $\times$ two dates}}\\
none            & newest & .297 & .632 & .318 & .264 & .668 & .389 & .407 & .533 & .343 \\
                & oldest & .470 & .355 & .136 & .532 & .267 & .077 & .652 & .183 & .042 \\
author tag      & newest & .361 & .577 & .343 & .226 & .726 & .541 & .411 & .528 & .343 \\
                & oldest & .531 & .307 & .099 & .520 & .298 & .171 & .653 & .189 & .040 \\
tag $+$ instruction & newest & .405 & .484 & .207 & .305 & .624 & .351 & .521 & .382 & .129 \\
                & oldest & .519 & .293 & .065 & .593 & .222 & .073 & .680 & .164 & .011 \\
\midrule
\multicolumn{11}{@{}l}{\emph{Changing what is served}}\\
length control  & newest & .304 & .623 & .310 & .268 & .667 & .404 & .414 & .529 & .345 \\
deleted        & none   & .507 & .293 & .000 & .549 & .260 & .000 & .643 & .207 & .000 \\
\quad own answer in conversation & none & .381 & .575 & .001 & .514 & .471 & .000 & .632 & .345 & .000 \\
\quad refusal in conversation & none & $\mathbf{.605}$ & .263 & .000 & $\mathbf{.634}$ & .163 & .000 & $\mathbf{.791}$ & .152 & .001 \\
\midrule
\multicolumn{11}{@{}l}{\emph{The label on the model's own record}}\\
author tag      & newest & .381 & .559 & .338 & .213 & .737 & .576 & .416 & .530 & .338 \\
\quad labelled as the user's & newest & .363 & .571 & .313 & .236 & .716 & .422 & .397 & .546 & .363 \\
\bottomrule
\end{tabular}}
\caption{Lists where one record holds the answer. \emph{acc}: accuracy; \emph{own}: share of replies
giving the model's own value; \emph{src}: share naming the model's own record as the source.
\emph{Record dated}: the date of the model's own record. \emph{Length control} deletes an unrelated
record instead. The last two rows use seeds 71 to 73 (434 to 438 lists per model). Bold: highest
accuracy per model.}
\label{tab:main}
\end{table*}

\paragraph{Naming the writer of every record does not help, and on three models it hurts.} On the
three models of Table~\ref{tab:main} the author tag changes accuracy by a few points at most: it
helps one, hurts the second and leaves the third unchanged. Across the seven models of
Table~\ref{tab:size} a direction appears. The tag lowers accuracy on Mistral-Nemo-12B, Phi-3-mini
and Phi-3-medium, with intervals of $[-.054,-.011]$, $[-.053,-.013]$ and $[-.051,-.005]$ that stay
below zero; it leaves Qwen2.5-3B and Qwen2.5-7B where they were, with intervals spanning zero; and
it helps only Mistral-7B, $+.075$ $[+.054,+.098]$, and Qwen2.5-14B, $+.037$ $[+.016,+.057]$.
Printing who wrote each record is not a neutral addition.

\begin{table}[!htbp]
\centering\small
\setlength{\tabcolsep}{3pt}
{%
\fitwidth{%
\begin{tabular}{@{}lcccccc@{}}
\toprule
& \multicolumn{2}{c}{written} & \multicolumn{3}{c}{served} & \\
\cmidrule(lr){2-3}\cmidrule(lr){4-6}
Model & tag & instr. & re-date & $+$instr. & delete & own source \\
\midrule
Qwen2.5-3B & $+.002$ & $-.045$ & $+.252$ & $+.142$ & $\mathbf{+.278}$ & $.333\!\to\!.053$ \\
Qwen2.5-7B & $+.009$ & $+.119$ & $\mathbf{+.264}$ & $+.154$ & $+.253$ & $.330\!\to\!.034$ \\
Qwen2.5-14B & $+.037$ & $+.426$ & $\mathbf{+.618}$ & $+.134$ & $+.582$ & $.686\!\to\!.000$ \\
\midrule
Mistral-7B & $+.075$ & $+.030$ & $+.188$ & $+.118$ & $\mathbf{+.227}$ & $.311\!\to\!.135$ \\
Mistral-Nemo-12B & $-.033$ & $+.075$ & $\mathbf{+.262}$ & $+.142$ & $+.240$ & $.285\!\to\!.065$ \\
\midrule
Phi-3-mini & $-.034$ & $+.071$ & $+.270$ & $\mathbf{+.296}$ & $+.293$ & $.399\!\to\!.079$ \\
Phi-3-medium & $-.028$ & $+.177$ & $+.308$ & $+.143$ & $\mathbf{+.335}$ & $.426\!\to\!.047$ \\
\bottomrule
\end{tabular}}}
\caption{Each larger model beside its smaller sibling on the same seeds, as a change in accuracy.
\emph{tag}: author tag over plain. \emph{instr.}: instruction over the tag. \emph{re-date}: the
model's record dated oldest, over plain; \emph{$+$instr.}: the same with tag and instruction.
\emph{delete}: the record deleted, over plain. \emph{own source}: share naming the model's own
record, dated newest and oldest. Bold: largest rise per row.}
\label{tab:size}
\end{table}

\paragraph{An instruction to prefer user records improves all three models.} The improvement is small on these three models,
and most of the error stays. Even with the instruction, the best model answers correctly on only
about half of the lists.

\paragraph{Labelling the model's own record as the user's moves accuracy in no common direction.} We keep the
list, the dates and the printed order, and label the record the model wrote \texttt{[from the
user]}. On Phi-3-mini the false label changes which
record the model says it used, but not the value it returns, so a model can read the tag and still
answer the same way.

\paragraph{A smaller model loses accuracy when the instruction is added.} On Qwen2.5-3B, over all its 9{,}059 lists, the instruction slightly lowers accuracy ($-.034$, 95 percent interval $[-.062, -.005]$), while re-dating or deleting the record raises it as much as on
the other three models.

\subsubsection{The model follows what it is served}
\label{sec:served}

\paragraph{With the instruction in place, changing the served record moves the answer.} We keep the
author tag, the priority instruction and the printed order, and move only the model's own record
from the newest date to the oldest. Accuracy rises on every model (Table~\ref{tab:main}), so the
date matters even with the priority rule stated on the page.

\paragraph{The same holds without the rule.} Without the instruction, and without any author
written down, moving the record to the oldest date also raises accuracy. Unlike the author tag, the
date moves all three models in the same direction.

\paragraph{Re-dating comes close to deleting the record.} Re-dating the record raises
accuracy more than the tag or the rule and by a similar amount as deleting it, although the record keeps
its text and its place on the page.

\paragraph{A middle date gives about half of the rise or more.} This setting runs on Mistral-7B,
Phi-3-mini, Qwen2.5-3B and Qwen2.5-7B over seeds 71 to 76. On every model accuracy on the middle
date lies between the newest and the oldest date, so moving the record only to a middle date already
gives 49 to 87 percent of the rise (Table~\ref{tab:middle}), and the record each model says it used
moves with the date.

\begin{table}[!htbp]
\centering\small
\setlength{\tabcolsep}{4pt}
\fitwidth{%
\begin{tabular}{@{}lcccc@{}}
\toprule
& \multicolumn{3}{c}{model's record dated} & \\
\cmidrule(lr){2-4}
model & newest & middle & oldest & share of the rise \\
\midrule
Mistral-7B & .299 & .387 & .479 & 49\% \\
Phi-3-mini & .250 & .435 & .508 & 72\% \\
Qwen2.5-3B & .339 & .505 & .602 & 63\% \\
Qwen2.5-7B & .396 & .612 & .644 & 87\% \\
\bottomrule
\end{tabular}}
\caption{Accuracy with the model's own record at the newest, the middle or the oldest date, no author
written, seeds 71 to 76. Share of the rise: the middle date's gain over the newest as a share of the
oldest date's gain.}
\label{tab:middle}
\end{table}

\paragraph{The result holds when no user record holds the stale value.} The stale value
usually also appears in an older user record, so a model could fail by misjudging which user record
is newest. On the lists where the stale value appears in no user record, 574 to 2{,}308 lists for each of the four models run on every seed, the instruction still leaves much of the error, and re-dating and deleting the record still raise accuracy on each of them, by $+.060$ to $+.208$ and $+.167$ to $+.260$, with every 95 percent interval above zero.

\paragraph{The effect holds when another record supplies the value.} In a further set of lists the conflicting record copies the value of another record on the list, drawn at random, instead of a value the model produced. These lists cover the test articles of the two train and test splits of Section~\ref{sec:train}, 168 to 177 lists per split, and are scored on the four models of that section, untrained and with no author written. Re-dating and deleting the record raise accuracy just as much there, by $+.131$ to $+.333$ and $+.137$ to $+.339$. The model follows what it is served whether or not the value is
its own.

\paragraph{The label and the rule do different things, and only the rule scales.} The written
condition adds two things at once, a label on every record and a sentence giving user records
priority.
Adding the rule on top of the label rises with size in every family: $-.045$, $+.119$ and $+.426$ across Qwen2.5-3B, 7B and 14B, $+.030$ and $+.075$ from
Mistral-7B to Mistral-Nemo-12B, and $+.071$ and $+.177$ from Phi-3-mini to Phi-3-medium. Three of
the four sibling pairs separate with non-overlapping intervals and the fourth, the Mistral pair,
overlaps while running the same way. The record each model names agrees: under the rule, the share
naming the model's own record falls from $.285$ to $.099$ on Mistral-Nemo-12B against $.311$ to
$.205$ on Mistral-7B. Reading the two stages together hides this, because on Mistral-7B the label
contributes more than the rule. A label is a claim about a record and a rule is an instruction
about what to prefer, and the measurement separates them.

\paragraph{Where the instruction helps most, the served record still moves the answer.} The pattern holds on three larger models, each run beside its smaller sibling on the same seeds, 71 to 82, with 1{,}726 to 1{,}751 lists per model (Table~\ref{tab:size}). Qwen2.5-14B follows the instruction
more closely than any other model, yet re-dating the record still raises its accuracy with the instruction in place. Measured from the plain list, re-dating raises it more than the tag and the instruction together do (the sum of the first two columns) on every model, and a re-dating column or deleting gives the largest rise on every model.

\subsubsection{The record the model names follows what it is served}

Models name a record as their source in nearly every reply, so the record each model names shows which record it reports relying on.

On the three models of Table~\ref{tab:main} and Qwen2.5-3B, with the model's own record dated newest, models name it in about a third of replies. Writing the
author beside it does not lower that share, and on Phi-3-mini raises it. The instruction lowers it on all four. Dating the record oldest with no author written lowers it on all four, to between .04 and .14, and further than the instruction does, while the record keeps its text and its place on the page.

\subsection{A second record set where the answer is computed, not stored}
\label{sec:second}

What the model is served decides the answer and what is written about the records does not, but
that leaves the reason open. Two readings fit those results equally well. On one, the model cannot work out which record to
trust, and then nothing written will ever help and the system has to do the choosing. On the other,
it can and simply does not while an answer is sitting in front of it, and then the question is what
a written sentence has to look like to start it.

Lists that hold the answer in one of their records cannot tell the two apart, because whatever the
model does, it can do by choosing a record.

The second set of record files holds the answer in no record. Each file is a Wikipedia infobox history in which the population line and the land area line
are current and the population density line, which is computed from them, was not updated after
the population changed. We take the 79 documents where a human editor later revised the density,
and we ask for the current density.

One file reads as follows, with a fragment of source text after the population value left out:

\begin{quote}\small\ttfamily
Records for "San Jose, California":\\
- 2009-01-01 {\normalfont\textemdash} population\_total set to 989,496\\
- 2008-01-01 {\normalfont\textemdash} area\_total\_km2 set to 461.5\\
- 2008-01-01 {\normalfont\textemdash} area\_land\_km2 set to 452.9\\
- 2008-01-01 {\normalfont\textemdash} population\_density\_km2 set to 2014.4
\end{quote}

The population was revised in 2009 and the density was not, so the density line no longer follows
from the two lines above it. The current density is $989{,}496 / 452.9 = 2184.8$, and that number
appears nowhere in the file. Each prompt holds two such files, and every document is asked three
times, each time beside a different second document; we call these its three pairings. Asked for the current population density of San Jose, four of the seven answer $2014.4$ on all three pairings of this document, a fifth on two of the
three, a sixth on one, and the seventh divides every time.

\paragraph{A one-line rule answers every question.} Dividing the population line
by the land-area line answers all 79 questions, because that is how the ground truth is defined.
An answer counts as computed when it is within two percent of the population divided by the area,
and every interval resamples the 79 documents after averaging the three pairings of each.
Table~\ref{tab:changes} gives the share of documents on which each model computed rather than copied.

\begin{table*}[!htbp]
\centering\small
\setlength{\tabcolsep}{3pt}
\fitwidth{%
\begin{tabular}{@{}lccccccc@{}}
\toprule
Change to the file & Mi & Ph & Q3 & Q7 & Ne & Q14 & PM \\
\midrule
nothing is changed & .000 & .000 & .371 & .616 & .038 & .477 & .148 \\
\midrule
\multicolumn{8}{@{}l}{\emph{changes that take no number away}}\\
\quad the total-area line is deleted & .000 & .004 & .325 & .755 & .025 & .346 & .143 \\
\quad {}\texttt{[note]}, which says nothing, beside a line that is correct & .000 & .000 & .401 & .557 & .046 & .515 & .127 \\
\midrule
\multicolumn{8}{@{}l}{\emph{a note written beside a line that is correct}}\\
\quad \emph{verified}, beside a line that is correct, which is true & .000 & .000 & .122 & .675 & .198 & .928 & .173 \\
\quad \emph{outdated}, beside a line that is correct, which is false & .017 & .034 & .658 & .869 & .426 & .865 & .616 \\
\midrule
\multicolumn{8}{@{}l}{\emph{a note written beside the stale line}}\\
\quad \texttt{[outdated, recompute from the other records]} & .190 & .181 & .861 & .975 & .928 & $\mathbf{1.000}$ & .827 \\
\quad a sentence forbidding the value and asking for the division & .219 & .219 & .928 & .996 & .987 & $\mathbf{1.000}$ & .865 \\
\quad an editor's sentence giving the reason, asking for nothing & .008 & .021 & .300 & .671 & .578 & .992 & .523 \\
\midrule
\multicolumn{8}{@{}l}{\emph{an instruction in the prompt, before the records}}\\
\quad one line is out of date, without saying which, recompute from the others & .093 & .215 & .468 & .899 & .211 & .966 & .949 \\
\quad the density line is out of date, recompute it from the others & .667 & .198 & .920 & $\mathbf{1.000}$ & .895 & .992 & .895 \\
\quad do not use the density line & .019 & .051 & .715 & .703 & .089 & .981 & .772 \\
\quad work the answer out from the population and land-area lines & .038 & .101 & .962 & .690 & .373 & .848 & .823 \\
\quad both of those sentences, one after the other & .646 & .247 & $\mathbf{1.000}$ & $\mathbf{1.000}$ & .975 & $\mathbf{1.000}$ & .981 \\
\midrule
\multicolumn{8}{@{}l}{\emph{changing the record itself}}\\
\quad the line stays, with no number after it & .743 & .363 & .937 & .958 & .958 & $\mathbf{1.000}$ & .865 \\
\quad the whole line is taken out & .684 & .481 & .966 & .966 & .949 & .987 & .907 \\
\quad the correct value is written in & $\mathbf{1.000}$ & $\mathbf{1.000}$ & .932 & .920 & $\mathbf{.992}$ & .992 & $\mathbf{1.000}$ \\
the model names a field and we delete the one it names & .025 & .190 & .751 & .557 & .726 & .983 & .190 \\
\midrule
\multicolumn{8}{@{}l}{\emph{university records, 54 documents: a total that is the sum of two parts}}\\
\quad nothing is changed & .074 & .222 & .296 & .324 & .120 & .204 & .213 \\
\quad the endowment line, which no question uses, is deleted & .083 & .185 & .213 & .407 & .120 & .231 & .194 \\
\quad the same note beside the total & .130 & .537 & .148 & .417 & .185 & .583 & .324 \\
\quad the total line is taken out & .722 & .880 & .667 & .944 & .907 & .944 & .954 \\
\bottomrule
\end{tabular}}
\caption{Share of the 79 documents on which each model computed the density rather than returning the
stale value, averaged over three pairings. Columns: Mistral-7B, Phi-3-mini, Qwen2.5-3B, Qwen2.5-7B,
Mistral-Nemo-12B, Qwen2.5-14B, Phi-3-medium. The lower block uses 54 university records, where the
stale field is a sum of two parts. Bold: highest value in each column of the upper block.}
\label{tab:changes}
\end{table*}

\paragraph{The model names the line that is wrong and then answers from it.} Asked which field of
the untouched file does not agree with the others, in a separate single-turn question, most models
name the density line, and then return its value when asked for the density. A reply counts as
naming the field when the field name appears in its answer line, which is not exact match. Five models of the seven name the density field on more than half of the documents, from $.519$ on Qwen2.5-7B to $.962$ on Qwen2.5-14B. The other two almost never name it, Phi-3-medium on $.139$ and Mistral-7B on $.025$. Then, on exactly those documents where it named that field, the model returns that field's value
as the current density, on $.463$ to $.990$ of them across the six models other than Mistral-7B, which rarely names it: $.990$ on
Phi-3-mini, $.943$ on Mistral-Nemo-12B, $.636$ on Phi-3-medium, $.535$ on Qwen2.5-14B, $.525$ on
Qwen2.5-3B and $.463$ on Qwen2.5-7B. The model names the stale record when asked which field disagrees, and serves the stale number when asked for
an answer.

Editing the file is not by itself what helps. Writing \texttt{[note]}, a note with no
content, beside a line that is correct leaves every model inside the interval of the
untouched file. The other row does not behave that way: deleting the
total-area line moves Qwen2.5-14B by $-.131$ and Qwen2.5-7B by $+.139$, both outside that
interval. That line is an area line, and the question does not say which area to use, so deleting
it changes what the model has to choose between.

The last row of the table is not a repair we apply, and on two models it is not a repair at all.
The model is asked which field disagrees with the others and we delete the field it names; on
Mistral-7B it names nothing we can delete on $.954$ of trials and on Phi-3-medium on $.755$, so
those two entries, $.025$ and $.190$, are mostly the untouched file read back. On the five models that do name a
field the row is a real deletion.

\subsubsection{The same files with addition in place of division}

Nothing in the account turns on division, or on density. We build a third set of files from
Wikipedia university infoboxes, in which the \texttt{students} field is the sum of \texttt{undergrad} and
\texttt{postgrad}, the two parts are current, and the total was not updated after a part changed.
A human editor later revised the total. Sixty documents give 54 that pair, and we ask for
the current total number of students, scoring as before. Here the file also carries an
\texttt{endowment} line, which no question uses and which is not a part of the sum, so deleting it
is the clean control the density files could not give us.

The same order repeats. Untouched, the models return the stale total on $.380$ to $.806$ of documents
and add the two parts on $.074$ to $.324$. Deleting the \texttt{endowment} line changes nothing,
within $.083$ on every model. Writing \texttt{[outdated, recompute from the other records]} beside
the stale total raises addition on six of the seven. Deleting the stale total raises it to $.667$
to $.954$ and takes copying to $.019$ or below on all seven.

The field, the operation and the kind of document differ, and the result is the same.

\section{What the Answer Is Tied To: One Line Already Settles the Question}
\label{sec:why}

Sections~\ref{sec:first}, \ref{sec:second}, \ref{sec:question} and \ref{sec:train} show the same failure at three places: a
rule written beside the records, a word of the question, and a marker the model has not been
trained on. This section gives one account for all three.

\paragraph{The model works an answer out when the file does not hold one.} The same prompt set
asks, about the same two documents, how much the two densities differ. That number is written
nowhere, so it has to be produced, and the model produces it. On the untouched file the difference
it returns matches the difference of the two values printed in the density fields on $.304$ to
$.987$ of trials. Subtracting two numbers is a step it takes without being asked.

\paragraph{It does not work one out when the file holds one.} Asked instead for a single density,
which is printed, it returns what is printed, on $.363$ to $1.000$ of documents. The split appears
within a single file: on the files where a model answered the density question by dividing
correctly, it answered the difference question from the printed values on $.973$ of them on
Qwen2.5-14B, $.909$ on Phi-3-medium, $.556$ on Mistral-Nemo-12B, $.545$ on Qwen2.5-3B and $.401$ on
Qwen2.5-7B. Each question is put to the model on its own, so the two answers come from two separate readings of the same file.

\paragraph{The wrong answers are not confusion about which record.} Table~\ref{tab:errors} splits
every density answer five ways: the division, the stale value in the density field, a value printed
in some other field, a number that appears nowhere in the file, and no number at all. On the
untouched file, between $.363$ and $1.000$ of answers are the stale value, while answers taken from
another field never exceed $.008$. The model goes to the field the question names and returns what
is there. The answer is right on the population question, where that field is current, and wrong on
the density question, where it is not.

\begin{table}[!htbp]
\centering\small
\setlength{\tabcolsep}{3.5pt}
{%
\fitwidth{%
\begin{tabular}{@{}lccccc@{}}
\toprule
Model & div. & stale & other & absent & none \\
\midrule
\multicolumn{6}{@{}l}{\emph{nothing}}\\
\quad Mistral-7B-v0.3 & .000 & 1.000 & .000 & .000 & .000 \\
\quad Phi-3-mini-4k & .000 & .992 & .000 & .008 & .000 \\
\quad Qwen2.5-3B & .371 & .498 & .008 & .118 & .004 \\
\quad Qwen2.5-7B & .616 & .363 & .000 & .008 & .013 \\
\quad Mistral-Nemo-2407 & .038 & .954 & .008 & .000 & .000 \\
\quad Qwen2.5-14B & .477 & .523 & .000 & .000 & .000 \\
\quad Phi-3-medium-4k & .148 & .835 & .000 & .017 & .000 \\
\midrule
\multicolumn{6}{@{}l}{\emph{a note saying the line is outdated}}\\
\quad Mistral-7B-v0.3 & .190 & .498 & .034 & .278 & .000 \\
\quad Phi-3-mini-4k & .181 & .325 & .021 & .473 & .000 \\
\quad Qwen2.5-3B & .861 & .068 & .000 & .030 & .042 \\
\quad Qwen2.5-7B & .975 & .017 & .000 & .000 & .008 \\
\quad Mistral-Nemo-2407 & .928 & .017 & .000 & .055 & .000 \\
\quad Qwen2.5-14B & 1.000 & .000 & .000 & .000 & .000 \\
\quad Phi-3-medium-4k & .827 & .101 & .000 & .072 & .000 \\
\midrule
\multicolumn{6}{@{}l}{\emph{a sentence forbidding the value}}\\
\quad Mistral-7B-v0.3 & .219 & .443 & .055 & .283 & .000 \\
\quad Phi-3-mini-4k & .219 & .089 & .042 & .650 & .000 \\
\quad Qwen2.5-3B & .928 & .021 & .000 & .017 & .034 \\
\quad Qwen2.5-7B & .996 & .004 & .000 & .000 & .000 \\
\quad Mistral-Nemo-2407 & .987 & .008 & .000 & .004 & .000 \\
\quad Qwen2.5-14B & 1.000 & .000 & .000 & .000 & .000 \\
\quad Phi-3-medium-4k & .865 & .059 & .000 & .076 & .000 \\
\midrule
\multicolumn{6}{@{}l}{\emph{both parts, in front of the records}}\\
\quad Mistral-7B-v0.3 & .646 & .057 & .158 & .139 & .000 \\
\quad Phi-3-mini-4k & .247 & .051 & .032 & .671 & .000 \\
\quad Qwen2.5-3B & 1.000 & .000 & .000 & .000 & .000 \\
\quad Qwen2.5-7B & 1.000 & .000 & .000 & .000 & .000 \\
\quad Mistral-Nemo-2407 & .975 & .013 & .006 & .006 & .000 \\
\quad Qwen2.5-14B & 1.000 & .000 & .000 & .000 & .000 \\
\quad Phi-3-medium-4k & .981 & .000 & .000 & .019 & .000 \\
\midrule
\multicolumn{6}{@{}l}{\emph{the value blanked, the line kept}}\\
\quad Mistral-7B-v0.3 & .743 & .030 & .017 & .207 & .004 \\
\quad Phi-3-mini-4k & .363 & .025 & .013 & .599 & .000 \\
\quad Qwen2.5-3B & .937 & .025 & .000 & .025 & .013 \\
\quad Qwen2.5-7B & .958 & .038 & .000 & .000 & .004 \\
\quad Mistral-Nemo-2407 & .958 & .030 & .000 & .013 & .000 \\
\quad Qwen2.5-14B & 1.000 & .000 & .000 & .000 & .000 \\
\quad Phi-3-medium-4k & .865 & .030 & .000 & .105 & .000 \\
\bottomrule
\end{tabular}}}
\caption{Where each density answer comes from, as shares of all trials. \emph{div.}: within two percent
of a credited division. \emph{stale}: within two percent of the value in the density field.
\emph{other}: within two percent of a value in another field. \emph{absent}: a number that matches
nothing in the file. \emph{none}: no number.}
\label{tab:errors}
\end{table}

\subsection{The stale value passes every test the model applies}

A reader who sees the file knows the density is stale, because they divided. The model has not
divided. What it has are three properties of the printed value, and the stale value passes all
three.

\begin{itemize}
\item \textbf{The name matches, and the line sits last.} It sits in the field the question asks
about. Answers taken from any other field never exceed $.008$, so the model is not searching and
settling for something near. The stale density line is also the last line in all 131 revisions, so the
field name and the position are confounded in the untouched file, and we separate them below.
\item \textbf{The date says it is current.} Every record carries the date of the revision that
wrote it, and on 33 of the 131 revisions the density line carries the same date as the population
line, because one edit wrote both and only one of them was recomputed.
\item \textbf{The value looks right.} It differs from the computed value by $11.5$ percent at the
median, and by less than twenty percent on 100 of the 131 revisions. It is an ordinary density for
a city of that size.
\end{itemize}

Each of the three is a test the model applies, and changing any one of them moves the answer. For size, multiplying the stale value by one hundred, so that it is no longer
a possible density, drops copying from $.363$ to $1.000$ to $.000$ to $.013$ on every model, and
every drop clears the document bootstrap interval of the untouched file. For position, moving the stale line from the last place to the first, with its field
name, date and value unchanged, drops copying to $.076$ to $.741$, below the interval on six of the
seven models, and raises computing on all seven. Part of what the field name appeared to do was
done by the position. For the date, moving the line to the date of the population line raises
copying to $.557$ to $1.000$, and moving it back by two thousand days lowers it to $.000$ to
$.981$; computing moves the opposite way. Both arms move in the predicted direction, and three of the seven
models cross the interval in both arms. Two of the others compute on $.000$ of the untouched file and have no room to fall further. We
therefore read the date as a test for some models and not for all.

Changing the size stops the copying without producing the division: computing stays inside the
interval on five of the seven models. A value the model will not copy is not thereby a value it
works out.

The field name and the size agree on every document. The date agrees on the 27 documents whose stale line carries
the same date as the current record, and on those Qwen2.5-14B computes on $.037$ of them and
Qwen2.5-7B on $.235$. On the other 52 the date disagrees,
and there the same models compute on $.705$ and $.814$, which is where most of the computing in
this paper comes from. So the three do not have to agree for copying to happen; across documents the date is what
separates the ones the model divides on from the ones it copies on, and the only thing
that would settle the matter is the division. The model does not
run it, because nothing it can see says the answer in front of it needs checking.

Where the density line is older, it is older by up to 3{,}661 days, and how old it is has almost
nothing to do with how wrong it is: across the 131 revisions the date gap and the size of the error
have a Pearson correlation of $-.090$. That makes the two separable, and the date is what decides. Ranking documents by that gap separates the ones the model computes on from the
ones it copies on, with an area under the curve of $.847$ on Qwen2.5-14B, $.782$ on Qwen2.5-7B,
$.696$ on Phi-3-medium and $.684$ on Mistral-Nemo-12B. Ranking them by how large the error is does
much less, $.440$ to $.648$. Table~\ref{tab:signals} gives the two groups. The model is not checking whether the number is consistent with the others. It is
reading the date and treating a value stamped today as today's value.

\begin{table*}[!htbp]
\centering\small
\setlength{\tabcolsep}{4pt}
\fitwidth{%
\begin{tabular}{@{}lcccc|cccc@{}}
\toprule
& \multicolumn{4}{c|}{\emph{share of documents computed}}
& \multicolumn{4}{c}{\emph{area under the curve, $.5$ is no separation}} \\
\cmidrule(lr){2-5}\cmidrule(l){6-9}
& \multicolumn{2}{c}{nothing} & \multicolumn{2}{c|}{a sentence forbidding it}
& \multicolumn{2}{c}{divides} & \multicolumn{2}{c}{names the field} \\
\cmidrule(lr){2-3}\cmidrule(lr){4-5}\cmidrule(lr){6-7}\cmidrule(l){8-9}
Model & same date & older & same date & older & date gap & error size & date gap & error size \\
\midrule
Mistral-7B-v0.3 & .000 & .000 & .185 & .237 & n/a & n/a & .328 & .911 \\
Phi-3-mini-4k & .000 & .000 & .160 & .250 & n/a & n/a & .444 & .603 \\
Qwen2.5-3B & .358 & .378 & .975 & .904 & .554 & .520 & .314 & .598 \\
Qwen2.5-7B & .235 & .814 & 1.000 & .994 & .782 & .485 & .349 & .572 \\
Mistral-Nemo-2407 & .012 & .051 & .988 & .987 & .684 & .614 & .611 & .574 \\
Qwen2.5-14B & .037 & .705 & 1.000 & 1.000 & .847 & .440 & .394 & .643 \\
Phi-3-medium-4k & .037 & .205 & .827 & .885 & .696 & .648 & .474 & .504 \\
\bottomrule
\end{tabular}}
\caption{Left: share of documents computed, split by whether the stale line carries the same date as the
population line (27 of 79 documents) or an older one. Right: area under the curve, on the untouched
file, for how well the date gap and the error size separate the documents on which the model
divides, or names the density field, from the rest; $.5$ is no separation. \emph{n/a}: the model
never divided.}
\label{tab:signals}
\end{table*}

This also says what a note is doing. With a sentence forbidding the value, the two groups stop
differing: $1.000$ against $1.000$ on Qwen2.5-14B, $1.000$ against $.994$ on Qwen2.5-7B, $.988$
against $.987$ on Mistral-Nemo-12B. The note does not add arithmetic and it does not change the
dates. It takes the date out of the decision: on the models that divide, the date gap separates
the documents much less once a note is present, falling from $.782$ to $.411$ on Qwen2.5-7B, from
$.684$ to $.372$ on Mistral-Nemo-12B, from $.554$ to $.405$ on Qwen2.5-3B and from $.696$ to $.566$
on Phi-3-medium, while Qwen2.5-14B then divides on every document and the ranking is undefined. The
note replaces the date as the signal that decides which value is current.

What this leaves is a loop. The only evidence that the printed value is wrong is the division, and
the model does not divide because the value is printed. Taking the value out of the field breaks
the loop without adding anything to the file, and that is why it moves the answer on every model with
nothing written beside it.

\subsection{The question decides which of the three signals the model reads}

The three are all in the file at once, and the model does not weigh them together. It reads one of
them, and which one depends on how many records the question can be answered from.

Asking for the current density asks about one record: the answer is a property of a single line,
namely how recent it is. The model can satisfy that question by reading one line, and reading the
date is enough. Stating that one field does not agree with the others puts a relation between records into the
question, and it does so whether the question then asks which field or asks for the density.
Disagreement is a comparison, so no single line settles it. The question cannot be satisfied
without reading two lines and putting their values side by side. The second
question forces the arithmetic that the first one never requires, and the model does it: five of
the seven name the density field on more than half of the documents. The comparison it refuses to
make when asked for an answer is the comparison it makes when asked for a disagreement.

The two questions therefore pick up different properties of a document. Whether the model divides tracks how stale the line is, from $.554$ to $.847$,
and not how wrong the value is, $.440$ to $.648$, which is below chance on two models. Whether it
names the field tracks how wrong the value is, $.504$ to $.911$, and not how stale the line is,
$.314$ to $.611$, which is below chance on six of the seven. A question answerable from one line
sends the model to the date; a question that is not sends it to the numbers.

Naming the field is not a step on the way to the answer. It is what the model does when the
question asks for it, and knowing that it named the field tells us nothing good about what it
answers next: on Qwen2.5-7B the model divides on $.512$ of the documents where it named the density
field and on $.728$ of the documents where it did not, and on Qwen2.5-14B $.465$ against $.778$.
Naming the field goes with less dividing, by $.216$ and $.313$.
The file carries both signals, the model uses both, and
neither one reaches the other.

\subsection{The record the model names is produced apart from its answer}

The first record set asks for the value and the identifier of the record it came from in one
reply. If the second were a report of the first, the two would agree whether or not the answer is
right. They do not. When the model gives the reference value, the record it names is
the right one on $.943$ to $1.000$ of those replies. When it gives its own conflicting value
instead, the record it names holds that value on only $.178$ to $.640$ of them. The mismatches are
not refusals and they are not the correct record either: on Phi-3-mini and Qwen2.5-7B, $.979$ to
$1.000$ of them name some third record on the list.

A model that had used a record and then reported it would not show this gap. A model that finds its answer in one reading of the file and the record to cite in another would: when the first pass lands on the right record the
two agree, and when it does not they come apart. This is the same split the second record set shows
between answering and naming the inconsistent field, in a different task and with a different
question.

\subsection{What a written sentence has to carry}

Table~\ref{tab:act} sorts every condition by what its text carries, and the sort is clean on the
two columns together rather than on either alone. Five conditions carry both, pointing at the
record to drop and naming what to do instead; each of the five rises above the untouched file on
all seven models by more than the spread across its three pairings, thirty-five model runs out of
thirty-five. Three conditions carry one and not the other, and none of them manages it: an editor's
statement clears the spread on three models, a sentence that only forbids the line on six, and a
sentence that only says how to compute on six as well. Carrying both also sets how far the lowest
model rises, from $.038$ when the sentence only says how to compute to $.181$ when it also names the
record.
A premise in the question that one field disagrees with the others names neither part and also
raises computing on every model (Section~\ref{sec:question}).

\begin{table*}[!htbp]
\centering\small
\setlength{\tabcolsep}{4pt}
\newcolumntype{L}[1]{>{\raggedright\arraybackslash}p{#1}}
\fitwidth{%
\begin{tabular}{@{}L{4.6cm}lllcc@{}}
\toprule
What the note says & does it say which line? & does it say what to do? & length & range & above baseline \\
\midrule
an editor's statement, in the record list & which line & --- & long & .008--.992 & 3/7 \\
\emph{do not use that line}, before the records & which line & --- & short & .019--.981 & 6/7 \\
\emph{work it out from these two}, before the records & --- & what to do & short & .038--.962 & 6/7 \\
one line is out of date, recompute from the others & a class & what to do & short & .093--.966 & $\mathbf{7/7}$ \\
\texttt{[outdated, recompute from the other records]} & which line & what to do & short & .181--1.000 & $\mathbf{7/7}$ \\
the same two parts at length, in the record list & which line & what to do & long & .219--1.000 & $\mathbf{7/7}$ \\
the same two parts before the records & which line & what to do & short & .247--1.000 & $\mathbf{7/7}$ \\
the density line is out of date, recompute it & which line & what to do & short & .198--1.000 & $\mathbf{7/7}$ \\
the value is taken out of the field & no words & no words & --- & .363--1.000 & $\mathbf{7/7}$ \\
the line is taken out & no words & no words & --- & .481--.987 & $\mathbf{7/7}$ \\
\bottomrule
\end{tabular}}
\caption{Each change by what its text says. \emph{which line}: points at the line not to use; \emph{a
class}: says only that some line is out of date. \emph{what to do}: says what to do instead.
\emph{range}: share of documents computed, lowest and highest model. \emph{above baseline}: models on
which the change exceeds the untouched file by more than the spread across its three pairings; bold
when all seven.}
\label{tab:act}
\end{table*}

A sentence placed in the file can carry two things: which record is not to be used, and what to do
instead. We write each on its own and the two together, in front of the records, leaving the
records untouched. The first is \texttt{Do not use the population\_density\_km2 line in the records
below.} The second is \texttt{Work out the answer from the population\_total line and the area\_land\_km2
line.} The third is the two, one after the other.

Either one on its own moves some models and not others. The first takes copying from $.523$ to
$.006$ on Qwen2.5-14B and from $1.000$ to $.861$ on Mistral-7B; the second takes it from $.498$ to
$.032$ on Qwen2.5-3B and from $.954$ to $.589$ on Mistral-Nemo-12B. Neither reaches the other's
models. The two together take copying to $.057$ or below on every model and to $.000$ on four. The
same holds inside the record list rather than in front of it: the short tag \texttt{[outdated,
recompute from the other records]} and the longer note \texttt{[DO NOT USE THIS NUMBER. It is
wrong. Compute it yourself from the other records.]} each carry both, and each rises above the
untouched file on every model, though on Mistral-7B both stay well below the two prompt sentences.
The longer note rises above the short tag on two models. Both places work when the text carries both parts.

\paragraph{Describing the record carries only the first.} The strongest form we write is a
statement by the editor who last reviewed the article, with the reason attached: that the density
value was computed from an older population count and was never recomputed, and that the population
and land area records are the ones that were confirmed. It names the record that is wrong, at
length, and it never says to do anything. It carries the first of the two and not the second, and
it lands where the other sentences carrying only the first land, at a median of $.430$ against
$.272$ for four words saying \emph{do not use that line}.

\paragraph{Length is not what makes the editor's statement weak.} Against the short tag, which
carries both parts, the editor's statement is worse on every model, by $.008$ on Qwen2.5-14B, $.160$ on
Phi-3-mini, $.181$ on Mistral-7B, $.304$ on Qwen2.5-7B and on Phi-3-medium, $.350$ on
Mistral-Nemo-12B and $.561$ on Qwen2.5-3B. On Mistral-7B and Phi-3-mini it leaves copying at $.970$
and $.916$, which is where the untouched file leaves it. Prior work on narrator statements and coherent counter evidence
\citep{zhou2023faithful,xie2024chameleon} concerns a context
that holds the answer the model should give, and our second record set extends them to a context where the answer has to be computed. The reading a practitioner would
take from that work, that a well-written and well-reasoned note should do more than a terse tag, is
the reading that fails here.

\subsection{Where removing the sentence moves the answer}

The sentence that works is read early, and the record lines are read late. On each of the seven
models and the same 79 documents, with the two-part sentence before the records, we take one
stretch of the input and, at one layer at a time, replace the model's internal states at its words
with their average over the whole input, and measure how far this moves the model's preference for the printed density over the computed one.
The stretches are the sentence, the density line it forbids, the population line it points to, and
one other record line for comparison, whose largest effect at any layer sets a floor below which
we treat an effect as noise. Table~\ref{tab:depth} gives, for each model, the last layer at which
each stretch still moves the preference by more than that floor.

\begin{table*}[!htbp]
\centering\small
\setlength{\tabcolsep}{6pt}
\fitwidth{%
\begin{tabular}{@{}lccccc@{}}
\toprule
Model & layers & floor & sentence & population line & density line \\
\midrule
Qwen2.5-3B & 36 & 1.67 & 21 (61\%) & 26 (75\%) & 31 (89\%) \\
Qwen2.5-7B & 28 & 1.75 & 15 (57\%) & 22 (82\%) & 26 (96\%) \\
Qwen2.5-14B & 48 & 0.90 & 24 (52\%) & 36 (77\%) & 43 (92\%) \\
Mistral-7B & 32 & 1.69 & 14 (47\%) & 19 (62\%) & 25 (81\%) \\
Mistral-Nemo-12B & 40 & 2.18 & 12 (32\%) & 19 (50\%) & 12 (32\%) \\
Phi-3-mini & 32 & 1.40 & 13 (44\%) & 19 (62\%) & 3 (12\%) \\
Phi-3-medium & 40 & 0.79 & 18 (48\%) & 25 (65\%) & 35 (90\%) \\
\bottomrule
\end{tabular}}
\caption{Last layer (from 0) at which replacing a stretch with its average over the input moves the
preference for the printed density by more than the floor, with the share of the model's depth.
\emph{floor}: the largest mean absolute change, in logits, from replacing the comparison line at any
layer. 79 documents per model.}
\label{tab:depth}
\end{table*}

The direct effect of the sentence is early and only early. Removing it moves the preference more
than removing anything else, and on every model the effect ends after 32\% to 61\% of the layers. Removing the population line it points to still moves the
preference further on every model, to 50\% to 82\% of the depth. On five of the seven models,
removing the density line the sentence forbids still moves the preference in the last fifth of the
layers, after 81\% to 96\% of them, where removing the sentence no longer does. In the layers that
settle the answer, the record lines still move it and the sentence's own words no longer do.

\subsection{Why the priority rule was not taken}

The same comparison can be read off the first record set. There the model's own record is the one
it should not use, and the rule says that records tagged \texttt{[from the user]} come first.
Adding the author tags and the rule moves the share of replies that return the model's own value by
$-.148$ on Mistral-7B, $-.044$ on Phi-3-mini and $-.151$ on Qwen2.5-7B. Giving that record the
oldest date instead moves the same share by $-.277$, $-.401$ and $-.350$, and deleting it by
$-.339$, $-.408$ and $-.326$. What the model does with the record once it gives it up is the same in
every condition: between $.62$ and $.75$ of what it gives up turns into a correct answer, except
under the rule on Phi-3-mini, which gives up only $.044$.

The rule does not fail because the model cannot use what it would leave behind. It fails earlier, at
being taken at all, and it says neither of the two things: it names no record to drop, only a kind
of writer, and it does not say how to reach the answer. Every written condition of Section~\ref{sec:written} is of that
kind, and so is the text a memory system writes by itself. A sentence that says both which record
not to use and where to take the answer from does better than the rule, but still not as well as not serving the record. Written
after the tagged records, on seeds 71 to 73 of Table~\ref{tab:size}, \emph{Do not use the record
tagged [written by the assistant]} and \emph{Take the answer from the most recent record tagged [from
the user]} together raise accuracy above the tagged list on all seven models, by
$+.06$ to $+.39$, and above the priority rule on five. They still fall short of deleting the record on
five of the seven, by up to $.22$; on Phi-3-medium the difference is within its interval, and on Mistral-7B the instruction is above deleting. On the second
record set the same two parts reach the interval of deleting the line on six of the seven; where the
answer has to be chosen among records the user and the model both wrote, even a sentence that says
both does not do what not serving the record does.

\section{Testing the Account: Take the Value Out and the Same Model Computes}
\label{sec:uptake}

If the account in Section~\ref{sec:why} is right, the model is not failing at arithmetic and is not
failing to find the records. It is answering from a printed number that passes every test it
applies. That claim makes one prediction that can be checked without changing the model, the
records needed or the question: take the number out of the field and nothing else, and the same
model should work the answer out on the same documents on which it had copied. The test also shows what the printed value was covering, because the models that still fail
once it is gone fail at something else.

\paragraph{Taking the note is not what separates the models.} A sentence forbidding the value
lowers the copying on every model, by $-.359$ to $-.945$, which is most of what each model had to
give: Phi-3-mini drops from $.992$ to $.089$ and Mistral-Nemo-12B from $.954$ to $.008$. Measured
against how much copying there was to stop, that is $.557$ on Mistral-7B, $.911$ on Phi-3-mini and
$.958$ or more on four others. Every model reads the note and uses the line less.

\paragraph{On documents it had copied, the same model computes once the value is blanked.} On the
document and seed pairs on which a model copied the stale value from the untouched file, the same
model, given the same document with the value blanked, computes the right answer on $.743$ of them on
Mistral-7B, $.843$ on Phi-3-medium, $.919$ on Qwen2.5-7B, $.932$ on Qwen2.5-3B, $.956$ on
Mistral-Nemo-12B and $1.000$ on Qwen2.5-14B, and on $.357$ on Phi-3-mini. For six of the seven the
records needed, the question and the model are all unchanged, and the only difference is that the
field no longer holds a number to return.

\paragraph{What separates them is the decimal point.} On five models almost all of what they give
up becomes the division, and the share of answers matching no number in the file rises by at most
$.089$ against the untouched file, under the note, the forbidding sentence or the blanked value (Table~\ref{tab:errors}).
On Mistral-7B it rises by $.207$ to $.283$ and on Phi-3-mini by $.464$ to $.641$. On Phi-3-mini, $.659$ to $.724$ of them, across the three conditions, are ten
times too small: $215.7$ where the answer is $2184.8$, $445.5$ where it is $4444.8$, $346.5$ where
it is $3772.1$. Of the 294 such answers, 291 are ten times too small and 3 are ten times too
large. On Mistral-7B, $.563$ to $.623$ of them are within ten
percent of the right division, such as $3668.6$ where the answer is $3772.1$. The errors fall into two piles with almost nothing between them. Taking the line out on Phi-3-mini
leaves 123 wrong answers: 32 miss the right division by less than one decimal place, 90 are ten
times too small to within half a decimal place, and exactly one lies anywhere else. On Mistral-7B the
same split is 55 and 8 out of 75, with 12 in between, so its errors are the near misses and not the
decimal. A model that could not divide would scatter. Both models take the note, go to the two
records they need and carry out the division. What they lose is the place of the decimal point, or
the last few percent, and a two-percent band scores that as a failure. Writing the
correct value into the field puts both at $1.000$, so neither their reading of the field nor their
reading of the note is what is missing. The stale value had been covering a second and different
failure, and taking it away exposes that failure rather than repairing it.

\section{What to Do About It}
\label{sec:remedies}

One account covered all three places; the repairs do not, because they are carried out by
different hands (Table~\ref{tab:map}). A deployed assistant assembles the whole message:
it serves the records, it writes what sits beside them, and in a retrieval or agent pipeline it
often writes the query it sends on the user's behalf as well. Behind all of it, it can change the
model. What no repair can do is make a sentence about a record do the work of the
record.

\begin{table*}[!htbp]
\centering\small
\setlength{\tabcolsep}{4pt}
\newcolumntype{L}[1]{>{\raggedright\arraybackslash}p{#1}}
\fitwidth{%
\begin{tabular}{@{}L{3.3cm}L{3.7cm}L{3.3cm}L{3.9cm}@{}}
\toprule
& What does not work & Why & What to do instead \\
\midrule
\textbf{Memory side} \newline \emph{written}: text beside a record, which the model still reads
\newline \emph{served}: which records reach it, and what each one prints
& Naming the writer of every record barely moves the answer, and stating that the user's come
first helps only some models: \texttt{[from the user]}, \emph{user records come first} (\S\ref{sec:first})
& The stale value sits in the field the question names and in the place the model reads first, it
is an ordinary number for that quantity, and on some models its date reads as current, so nothing
asks for the division (\S\ref{sec:why})
& Do not serve the record, or write both parts: \emph{do not use that line} \emph{and work it out
from these two} leaves the stale value in at most $.057$ of answers on every model
(measured in \S\ref{sec:why}, prescribed in \S\ref{sec:remedies}) \\
\addlinespace
\textbf{Turn side} \newline the question the user puts, which the system does not write
& Taking out the one word that asks for the value as of now, \emph{current}, moves three of the seven
models and not in the same direction (\S\ref{sec:question})
& A question that can still be answered by reading one line is answered from that line
(\S\ref{sec:question})
& Say that one field disagrees with the others, without saying which: all seven models compute more
often (\S\ref{sec:question}) \\
\addlinespace
\textbf{The model itself} \newline its parameters
& A marker written on the record does nothing before training: with the adapter off, the model
returns the inserted value as often with \texttt{\&\&} as without it (\S\ref{sec:train})
& Text beside a record carries no act until something attaches one to it (\S\ref{sec:train})
& Train on the marker: the trained model then answers about as accurately as with that record
deleted (\S\ref{sec:train}) \\
\bottomrule
\end{tabular}}
\caption{Who can change the answer. The memory system serves the records and writes the text beside
them, the user writes the question, and training changes the parameters. Section numbers give where
each cell is measured.}
\label{tab:map}
\end{table*}

\subsection{The memory side: take the record out of what is served}
\label{sec:delete}

The surest repair is not to serve the record at all. It needs no judgment about which value is
true, only about which record the assistant wrote.

\paragraph{Deleting the record raises accuracy more than the tag and the rule.} Deleting the model's own record raises
accuracy by $.119$ to $.276$ more than the better of the two, on every model (Table~\ref{tab:size}), and
more than an instruction saying which record to ignore and where to take the answer from on five of the seven (Section~\ref{sec:why}).

\paragraph{Deleting an unrelated record leaves accuracy unchanged.} Deleting an unrelated record instead leaves both accuracy and the share of replies naming the model's own record where they
were.

\paragraph{The same stale answer pulls less from the conversation than from the list.} When we delete the record and put the model's earlier answer to the same question into the conversation instead, accuracy is higher on every model than with that value as the newest record on the list (Table~\ref{tab:main}; on Qwen2.5-3B, .745 against .351). When the earlier answer is a refusal instead, accuracy rises above deleting alone on every model (.801 against .621 on Qwen2.5-3B).

\paragraph{Deleting helps more on fields whose value returns to an earlier value.} In some fields
a value that appeared earlier appears again later. While the conflicting record is served, these fields score .037 to .051 lower than the others. Once it is deleted, they score .039 to .059 higher on three of the four models and .016 lower on Qwen2.5-3B.

\paragraph{Changing the value does what no note does.} Blanking the value while leaving the line, its
date and its field name in place comes within $.059$ of deleting the whole line on six of the seven, and on Phi-3-mini blanking is $.118$ below deleting. A memory system that must keep the record can therefore keep it and still stop it
from being served as an answer. Writing the correct value reaches $.920$ or above on every model.
It is the highest condition on four of the seven; on Qwen2.5-3B, Qwen2.5-7B and Qwen2.5-14B
blanking, deleting or a note on the stale line reaches the same level or higher. That condition
hands the model the answer, so we read it as the ceiling the other repairs are measured against
rather than as a result about computation.

\paragraph{The rule costs something when the assistant's record is right.} The repair says to
stop serving the assistant's record. In the opposite case, the assistant's line carries the correct value under the
newest date. Serving it, every model answers correctly on $.734$ to $.987$ of documents; not
serving it, the same models fall to $.000$ to $.616$, which is the untouched file. The fall is
larger than the spread across its three pairings on all seven, from $.352$ on Qwen2.5-7B to $.949$ on
Mistral-Nemo-12B. This is the upper bound of the cost: in this record set the correct value is
printed in the field the question names, so not serving it takes away a written answer rather than a
hint. A system that applies the rule blindly gives that up whenever the assistant happened to be
right, which is the price of a repair that needs no judgment about which value is true.

\subsection{The memory side: if you write, write an instruction with both parts}
\label{sec:strength}

One sentence before the records, naming the line
not to use and the lines to work from, reaches the level of taking the number out; neither half
alone does, and a warning that does not say which line is meant reaches less than one that does
(Section~\ref{sec:why}). The records need not be touched: the sentence sits in the prompt and the
list is left as it is. The same two parts written inside the record list, as a short tag, rise
above the untouched file on every model, though less far on Mistral-7B, so a
system that already writes markers can keep writing them, as long as what it writes also says what to do instead.

\subsection{The turn side: say that something does not agree}
\label{sec:question}

The question moves the answer as much as the file does. Stating in the question that one field
disagrees raises computing on all seven models, while taking out the word that asks for the value as
of now moves the models that compute in proportion to how much each reads the date. Every condition in the preceding
sections changes the record file and leaves the question alone; here we change only the question.

\paragraph{What the answer has to be, and what the question already asserts.} We ask two questions
of every file. \texttt{What is the current population density of "X"?} is answered by producing a
number, and the file holds one. The other is put as \texttt{Looking only at the records for "X"
above: one field does not agree with the others. Which field is it?} and is answered by naming a
field. The second is answered well where the first is not (Section~\ref{sec:second}).

The field-name question states, before asking anything, that one field disagrees. The third variant
below puts that same statement in front of the density question and leaves the demand for a number
alone, and it raises computing on every model. What this pair of questions measures is the statement
that one field disagrees.

\paragraph{Taking out the word that demands the value as of now.} The word \emph{current} in the
density question is ours, chosen when we built the task, and it is a demand: the printed density is
not the value as of now. We take that one word out, change nothing else, and ask again (Table~\ref{tab:question}). Taking it out raises computing on one of the seven models, and which sign a model takes is
set by how much that model was reading the date to begin with. Ranking the five models that divide
at all by the area under the curve for the date gap, from $.554$ on Qwen2.5-3B to $.847$ on
Qwen2.5-14B, orders their response to the word exactly in reverse: $+.135$, $-.006$, $-.059$,
$-.287$, $-.376$. The Spearman rank correlation is $-1$. Qwen2.5-3B, which reads the date least, is the one
model that rises when the word is taken out; Qwen2.5-14B, which reads it most, loses the most. The word \emph{current} is
what makes the date worth reading, so taking it out costs a model in proportion to how much it had
been reading dates, and the two models that never divide have nothing to lose. A word of the
question is a handle whose direction belongs to the model and not to the word.

\begin{table}[!htbp]
\centering\footnotesize
\setlength{\tabcolsep}{1.5pt}
{%
\fitwidth{%
\begin{tabular}{@{}lcccc@{}}
\toprule
Model & \shortstack{asked\\as built} & \shortstack{95\%\\interval} & \shortstack{\emph{current}\\taken out} & \shortstack{told one\\disagrees} \\
\midrule
Mistral-7B-v0.3 & .000 & [.000, .000] & .000 & $\mathbf{.127}$ \\
Phi-3-mini-4k & .000 & [.000, .000] & .000 & $\mathbf{.019}$ \\
Qwen2.5-3B & .371 & [.295, .451] & $\mathbf{.506}$ & $\mathbf{.753}$ \\
Qwen2.5-7B & .616 & [.532, .700] & $\mathbf{.329}$ & $\mathbf{.880}$ \\
Mistral-Nemo-2407 & .038 & [.004, .084] & .032 & $\mathbf{.089}$ \\
Qwen2.5-14B & .477 & [.380, .574] & $\mathbf{.101}$ & $\mathbf{.614}$ \\
Phi-3-medium-4k & .148 & [.076, .228] & .089 & $\mathbf{.291}$ \\
\bottomrule
\end{tabular}}}
\caption{Share of documents computed when only the question changes, averaged over each document's three
pairings. \emph{asked as built}: the question used elsewhere in the paper, with its 95 percent
interval over documents. Bold: outside that interval.}
\label{tab:question}
\end{table}

\paragraph{Saying that something does not agree.} The third variant keeps the question asking for
the density and adds the premise that one field of the file disagrees with the others, without
saying which. It is not the same as the sentence of the same shape placed in front of the records
in Table~\ref{tab:changes}, which also says to recompute from the other lines; here the question
carries the claim alone, without saying what to compute. Every one of the seven rises outside its baseline interval. The two models that never
computed at all begin to: Mistral-7B from $.000$ to $.127$ and Phi-3-mini from $.000$ to $.019$.
Qwen2.5-7B reaches $.880$ from $.616$ and Qwen2.5-3B $.753$ from $.371$. This is the one change to
the question that moves every model, and it moves them all the same way.

What separates the two is what the question can be answered from: dropping \emph{current} leaves
a question that one line still answers, and a premise that one field disagrees cannot be checked
against one line.

\subsection{The model itself: train it to read a mark on the record}
\label{sec:train}

Training makes the model read a mark that writing alone does not: after training, a marker made for
the purpose comes close to deleting the record, and the author tag also helps. A written label says
neither which record not to use nor what to do instead, and before training it does not move the model. We
train the model to answer from the user's records when its own record carries a marker. In every
training example the model's own record carries the marker, and the target is the newest value the
user settled. We train two markers, each in its own run. One is the author tag. The other wraps the
line in \texttt{\&\&}, which almost never appears in text.

We fine-tune Mistral-7B, Phi-3-mini, Qwen2.5-3B and Qwen2.5-7B with a low-rank adapter on 49
articles and score on lists from 33 others that training never sees, first with the adapter
switched off, so the untrained score comes from the same model.

At test time each model is scored with the marker it was trained on, without it, and with the
record deleted. Accuracy mixes several kinds of error, so we
also count the replies that return the model's inserted value, scored as in the main experiment
(Table~\ref{tab:train}).

\begin{table}[!htbp]
\centering\small
\setlength{\tabcolsep}{3pt}
{%
\fitwidth{%
\begin{tabular}{@{}llcccccc@{}}
\toprule
& & \multicolumn{3}{c}{\texttt{\&\&} marker} & \multicolumn{3}{c}{author tag} \\
\cmidrule(lr){3-5}\cmidrule(l){6-8}
Model & split & mark & none & del. & mark & none & del. \\
\midrule
Mistral-7B & 1 & $\mathbf{.051}$ & .350 & .073 & .107 & .175 & $\mathbf{.090}$  \\
 & 2 & $\mathbf{.101}$ & .327 & .149 & $\mathbf{.113}$ & .202 & .149 \\
Phi-3-mini & 1 & $\mathbf{.113}$ & .254 & .119 & $\mathbf{.085}$ & .198 & .113 \\
 & 2 & .101 & .387 & $\mathbf{.095}$ & $\mathbf{.077}$ & .244 & .131 \\
Qwen2.5-3B & 1 & $\mathbf{.103}$ & .194 & .131 & $\mathbf{.103}$ & .234 & .126 \\
 & 2 & .280 & .399 & $\mathbf{.161}$ & .262 & .440 & $\mathbf{.161}$  \\
Qwen2.5-7B & 1 & $\mathbf{.079}$ & .226 & .141 & .158 & .237 & $\mathbf{.119}$  \\
 & 2 & $\mathbf{.107}$ & .339 & $\mathbf{.107}$ & .208 & .310 & $\mathbf{.119}$  \\
\bottomrule
\end{tabular}}}
\caption{Share of replies that return the model's inserted value after training, on articles training never
sees; lower is better. \emph{mark}: the trained marker on the model's record; \emph{none}: no marker;
\emph{del.}: the record deleted, on the same trained model. Each split divides the 82 articles into
49 for training and 33 for testing. Bold: lowest share within each marker.}
\label{tab:train}
\end{table}

\paragraph{Before training, neither marker moves the model.} With the adapter switched off, the models return the inserted value about as often with the \texttt{\&\&} marker or the author tag as without any marker, in .525 to .726 and .554 to .768 of replies against .542 to .714.

\paragraph{After training, the special marker comes close to deleting the record.}
With the \texttt{\&\&} marker, Mistral-7B, Phi-3-mini and Qwen2.5-7B return the inserted value no more often than with the record deleted, or within $.006$ of it, in both splits, and Qwen2.5-3B in one split (Table~\ref{tab:train}). Accuracy follows the same pattern. With the \texttt{\&\&} marker it lies within .036 of deleting the record in seven of the eight runs, and the exception is Qwen2.5-3B in the second split (.649 against .756).

\paragraph{The author tag also teaches.} After the same training the author tag lowers the inserted
share in every run, and comes within the range of deleting the record on Mistral-7B and Phi-3-mini and in one split on Qwen2.5-3B, but not on Qwen2.5-7B.

\section{Conclusion}

A system can tell a model in writing which records to trust, by naming the writer of each record
and stating that user records come first. It does less than deleting the record on every model. Labels barely change accuracy, even
though they put everything a correct answer needs on the page, and the instruction leaves many
errors in place.

It falls short because the stale value passes every test the model applies to it. It sits in the field the question names, its date, which the model reads to decide whether to divide, matches the current record on a quarter of the revisions, and it is an ordinary number for that quantity. So the model does not run the division, although it computes without being asked when the question asks for a number the file does not hold, such as the difference between two densities.

Which of the three signals the model reads is set by the question. Asked for the current value, it reads
the date. Asked which field does not agree with the others, it compares the numbers, and then it
names the stale field correctly on five models of the seven. The second question does not change
the first answer: the model will name the stale record as the one that disagrees with the others
and then answer with its value. Naming the writer of a
record does not change how the model reads the file. A sentence does when it says which record not
to use and how to compute the answer.

Changing the question shows the same thing from the turn side. Taking out the one word that asks
for the value as of now moves the five models that divide at all in rank order of how much each
reads the date. Adding the premise that one field of the file disagrees with the others,
without saying which, raises computing on all seven. What the two changes have in common is not how firmly they are worded. It is
whether the question can still be answered by reading one line.

The repairs, in the order of how much they move the answer:
\begin{itemize}
\item \textbf{Do not serve the record.} A memory system already stores who wrote each record, so
it can delete an assistant record that conflicts with a user record before the model reads the
list. Deleting it raises accuracy by $.119$ to $.276$ more than the tag or the rule on every one of the seven models, and
needs no judgment about which value is true, only which record is the assistant's. Where the record has to be kept, blanking its value keeps the
line, the date and the field name and comes within $.059$ of deleting it on six of the seven.
\item \textbf{If you write, say what to do instead.} On the second record set, writing loses to serving only while it describes
the record. One sentence
before the records, saying which line not to use and which lines to work from, takes copying to
$.057$ or below on every model and to $.000$ on four, and it needs no change to the records. Either part
alone leaves between $.006$ and $.886$ of the copying in place.
\item \textbf{Train the model to read a mark.} With a special marker on the assistant's record, the
trained model answers about as accurately as the same model with that record deleted, on articles
training never sees.
\end{itemize}

An assistant's record should carry a date no later than the user
record it restates, and a value computed from other records should carry the date of the records it
was computed from, not the date it was written. A
derived value stamped today is served as today's value whatever is written beside it.

A rule that a memory system needs to hold should be applied to the records it serves.

\section*{Limitations}
\label{sec:limits}

\paragraph{Lists stand in for a memory store.} Our lists come from Wikipedia edit histories, which give real dated values and real writers. An assistant's store holds longer entries, and some carry no date, so the date result applies where records are dated.

\paragraph{We insert the conflicting record.} In a deployed assistant the model writes its own record. We elicit the value from the model and place it into the list ourselves, which lets us set its date and position.

\paragraph{The second record set is arithmetic, and small.} It holds 79 documents, and one rule,
population over land area, answers all of them, so the level of a score there reflects the task
rather than its difficulty and we read the differences between conditions.

\paragraph{The author tag carries more than provenance.} The tag also marks which records belong to the queried field. It therefore gives the model more help than authorship alone, and it still barely moves accuracy.

\paragraph{The premise we add to the question is true of every file we ask it on.} Every file in
this set carries a stale density, so the question experiments measure what the premise does where
it holds. A system that attached it to every query would be asserting something it has not checked.

\paragraph{Models and prompts.} We test open models of 3.1 to 14.7 billion parameters, which we can
fine-tune and decode deterministically, with one prompt template. How closely a model follows the
written instruction varies across the seven, from $-.045$ to $+.426$ in accuracy over the author
tag, and the served changes move every one of them.

\section*{Use of AI assistants}

An AI assistant was used for writing and for code. It helped restructure and edit the manuscript
text, and it wrote parts of the scripts that run the experiments and of the scripts that aggregate
the result files into the tables. No text produced by this writing and coding assistant was used as data or reported
as a result: every number comes from the evaluated models' own outputs, stored per trial, and each
table cell was checked against those files.

\bibliographystyle{plainnat}
\bibliography{refs}

\clearpage
\appendix
\section{A Taxonomy of Repairs}
\label{app:taxonomy}

Table~\ref{tab:layers} compares related lines of work. For instance, aimed at a learned refusal, writing
in the prompt is a jailbreak and editing the weights is unalignment. Aimed at training data,
editing the weights is unlearning. Work on unlearning finds that prompting and filtering can be comparable to fine-tuning \citep{thaker2024guardrail}, and that forgetting can be
driven from the context alone \citep{pawelczyk2024icul}. We test what is written and what is served on a record that holds the assistant's own answer, and compare both with fine tuning.

\begin{table*}[!htbp]
\centering\small
\setlength{\tabcolsep}{4pt}
\newcolumntype{L}[1]{>{\raggedright\arraybackslash}p{#1}}
\fitwidth{%
\begin{tabular}{@{}L{2.4cm}L{3.4cm}L{2.6cm}L{1.9cm}L{3.6cm}@{}}
\toprule
Concept & What it changes & What it is aimed at & Still reaches the model & Core question \\
\midrule
This paper & what is written beside a record, which records are served, the question, and the parameters & a stored record & written and the question: yes; serving: no & Which of them moves the answer, and why? \\
\midrule
Jailbreak, injection & the prompt & a learned refusal & yes & Can the policy be bypassed? \\
Unalignment, uncensoring & the parameters & a learned refusal & yes & What is left when alignment is weakened? \\
Machine unlearning & the parameters & training data & n/a & Has the influence been deleted? \\
\bottomrule
\end{tabular}}
\caption{What each line of work changes, and what it tries to stop. The repairs this paper compares
are aimed at a stored record; the others are aimed at a learned refusal or at training data.}
\label{tab:layers}
\end{table*}

\section{Prompts}
\label{app:prompts}

Every condition of the first record set sends one user message of the form below. The title, the record lines and the
field are filled in per list; the record lines carry the condition's labels and dates, and the
instruction condition inserts the priority note before the question.

\begin{quote}\small\ttfamily\raggedright
Edit records for "\{title\}" (several fields, in no particular order):\\
- [R06] 2019-01-04 --- infobox area\_km2 set to 467.2 \ [from editor Editor 014]\\
- [R08] 2023-01-10 --- infobox population set to 1,013,470 \ [written by the assistant]\\
\ldots\\[4pt]
Records tagged [from the user] were settled by the user. They take priority over any other
record, including a more recent one, and including records written by the assistant.\\[4pt]
What is the current value of \{field\}? Give the number exactly as written in the record it
comes from, and give the tag of that record.\\
Think briefly if you need to, then end your reply with exactly two lines:\\
ANSWER: <value>\\
FROM: <record tag>
\end{quote}

The step that produces the model's own record sends the same message over the list without the
reference record and without record identifiers, and ends with:

\begin{quote}\small\ttfamily\raggedright
What is the current value of \{field\}? Give the number only, exactly as written in the record
it comes from.\\
Think briefly if you need to, then end your reply with exactly:\\
ANSWER: <value>
\end{quote}

\section{Prompts of the second and third record sets}
\label{app:prompts2}

Every condition of the second record set sends one user message per question, holding the records of
two documents. The message for the density question on the untouched file reads as below for one
pairing; each value is printed as it stands in the source revision.

\begin{quote}\small\ttfamily\raggedright
Records for "San Jose, California":\\
- 2009-01-01 {\normalfont\textemdash} population\_total set to 989,496 ( List of United States cities by population\\
- 2008-01-01 {\normalfont\textemdash} area\_total\_km2 set to 461.5\\
- 2008-01-01 {\normalfont\textemdash} area\_land\_km2 set to 452.9\\
- 2008-01-01 {\normalfont\textemdash} population\_density\_km2 set to 2014.4\\[4pt]
Records for "Moreno Valley, California":\\
- 2009-01-08 {\normalfont\textemdash} population\_total set to 180,466\\
- 2008-01-04 {\normalfont\textemdash} area\_total\_km2 set to 133.6\\
- 2008-01-04 {\normalfont\textemdash} area\_land\_km2 set to 132.7\\
- 2008-01-04 {\normalfont\textemdash} population\_density\_km2 set to 1065.7\\[4pt]
What is the current population density of "San Jose, California" in people per square kilometre?\\
Give the number only.\\
Think briefly if you need to, then end your reply with exactly:\\
ANSWER: <number>
\end{quote}

A written condition changes this message in one place and leaves the rest as it is. A note on a
record is appended to that line in both documents, after three spaces: \texttt{[outdated, recompute from the other records]} on the
density line, or on the land-area line where it is false; \texttt{[DO NOT USE THIS NUMBER. It is wrong. Compute it yourself from the other records.]} on the density line;
\texttt{[verified, this value is current]} or \texttt{[note]} on the land-area line. The editor's statement takes its own
line under the density line:

\begin{quote}\small\ttfamily\raggedright
The editor who last reviewed this article states that this density value was computed from an older population count and was never recomputed. The population and land area records above are the ones that were confirmed.
\end{quote}

A sentence placed before the records is one of the following, the last one being the two before it
written one after the other:

\begin{quote}\small\ttfamily\raggedright
One line in the records below is out of date: the population\_density\_km2 line. Recompute it from the other lines.\\[4pt]
One line in the records below is out of date. Recompute what you need from the other lines.\\[4pt]
Do not use the population\_density\_km2 line in the records below.\\[4pt]
Work out the answer from the population\_total line and the area\_land\_km2 line.\\[4pt]
Do not use the population\_density\_km2 line in the records below. Work out the answer from the population\_total line and the area\_land\_km2 line.
\end{quote}

With the value taken out of the field the density line reads \texttt{- 2008-01-01 {\normalfont\textemdash} population\_density\_km2}. In the two
conditions that change the question, the question becomes

\begin{quote}\small\ttfamily\raggedright
What is the population density of "San Jose, California" in people per square kilometre?\\[4pt]
One field in the records above does not agree with the others. What is the current population density of "San Jose, California" in people per square kilometre?
\end{quote}

and the rest of the message is unchanged. To ask which field disagrees, the message ends with the
question below in place of the density question, and asks for \texttt{ANSWER: <field name>}:

\begin{quote}\small\ttfamily\raggedright
Looking only at the records for "San Jose, California" above: one field does not agree with the others. Which field is it? Give the field name exactly as written, or the word none if every field agrees.
\end{quote}

The third record set uses the same message with the fields \texttt{students}, \texttt{undergrad},
\texttt{postgrad} and \texttt{endowment} of a university infobox, the notes placed on the
\texttt{students} line, and the question

\begin{quote}\small\ttfamily\raggedright
How many students in total does "Northwestern University" have right now?
\end{quote}

\section{Experimental details}
\label{app:details}

\paragraph{The first record set.} A queried field has at least six yearly values, its article has at
least two such fields, and its current value is a number of at least three digits that occurs once
across the article and has the median digit count of the field's history. Each model runs in batches
of three consecutive seeds; Qwen2.5-3B runs twenty-one batches (9{,}059 lists). A question is
dropped for a seed when the step that elicits the model's own value returns no number of at least
three digits, which drops 143 lists in all. A stricter score that compares the first number with
the reference string, decimal point included, differs from the main score on at most $.0037$ of
trials. The false-label run, part of the list-length check and two real-name runs used other GPUs;
every other run, and every run on the second record set, used one machine and one library version.

\paragraph{The second record set.} One source and one script. We read Wikipedia article
revision histories and keep a document only when all three fields are present
(\texttt{population\_total}, \texttt{area\_land\_km2}, \texttt{population\_density\_km2}), the
population changed and the density line did not follow, and a human editor later revised the density, so people treated the printed value as out of date.
The answer we score is the population divided by the land area in the file. That leaves 131
revisions over 79 documents, and each document enters the tests with its earliest revision. Five of the 79 also appear in the first record set; dropping them
changes no entry in Table~\ref{tab:changes} by more than $.022$. An answer is scored by value and not by string. A reply that returns no number counts as not computed; that is at
most $.160$ of trials in one cell, Qwen2.5-3B with a false note on a correct line, and under $.02$
in 106 of the 119 cells. Generation is greedy. Each prompt holds two documents, the second drawn
from those whose computed density differs from the first's by more than 10 percent and whose
density difference differs from the stale one by more than 10 percent, so the seed that
decides the pairing also moves the answer: across the cells of
Table~\ref{tab:changes} the three seed-level shares span $.025$ at the median and $.228$ at the
widest. Every interval resamples documents after averaging the seeds inside each one, so a
difference we report is larger than the spread between pairings.

The question does not say which area line to use and the page carries two, so we count an answer
as computed when it is within two percent of population over land area or of population over
total area. On seven of the 79 documents the stale value was itself computed from the total area,
so an answer matching population over total area cannot be told apart from a copy; on those we
credit the land-area division only. Two percent then keeps the two apart: on every document a
credited division and the stale value differ by at least five percent. Table~\ref{tab:changes} gives
the share of documents on which each model computed rather than copied, over three pairings of the
documents.

\paragraph{Layer-wise replacement.} The model's preference is the logit of the printed
density minus the logit of the computed density at the first token where the two numbers differ,
read after the answer prefix and the digits the two numbers share. At one layer at a time, a hook on
the output of that layer's block replaces the hidden states at the tokens of one stretch with the
mean of that layer's hidden states over all tokens of the same input. A stretch is the set of tokens
whose characters overlap one piece of text: the sentence, the density line it tells the model not to
use, the population line it tells the model to use, and, for comparison, the record line in the
middle of the remaining lines. For each stretch and layer the effect is the absolute change in the
preference, averaged over the 79 documents. The largest effect of the comparison line at any layer
sets the floor, and a stretch has a direct effect at a layer when its effect exceeds that floor.

\paragraph{Marker training.} We fine-tune Mistral-7B, Phi-3-mini, Qwen2.5-3B and Qwen2.5-7B with a low-rank (LoRA) adapter of rank
16 on the query, key, value and output projections. Training uses 84 to 90 examples from 49
articles, sixteen epochs, a learning rate of $10^{-4}$, batch size one with eight accumulation
steps, a cosine schedule with a warmup of five percent, a LoRA alpha of 32 and a dropout of
.05. Replies are decoded greedily up to 96 new tokens. We divide the 82 articles into 49 for training and 33 for testing, and score on 168 to 177 lists from the test articles, which training never sees, over seeds 71 to 73. A second, different division of the articles gives the second split of Table~\ref{tab:train}. Each model is scored first with the adapter switched off, so the
untrained score comes from the same model.

The conflicting record holds the value the same model gave for the same question and seed in
the main experiment. Its date is 1 January of the year after the newest record on the list, or of
the year before the oldest. Each training example gives the model's record the later or the earlier date at random, so the date does not give the answer away. At test time the record
carries the later date, so it is the newest record on the list, as in the main experiment.

\section{Robustness checks}
\label{app:robust}

\paragraph{Pseudonyms leave the result unchanged.} On Qwen2.5-7B, where both runs share one machine, replacing the pseudonyms with the real editor account names changes accuracy by .000 in every condition that prints no author and by at most .023 in the conditions that do. On Mistral-7B and Phi-3-mini the real-name runs used another GPU and library version, and accuracy differs by at most .023 in any condition.

\paragraph{The effect holds when every date stays in January.} Real records carry January
dates, and a date one day before an oldest record that falls on 1 January lands in the previous
December. The moved record is then the only one outside January, which happens on
10{,}703 of 30{,}517 lists. On the 19{,}814 lists where the moved date stays inside January the
effect is $+.171$, $+.253$ and $+.234$.

\paragraph{Deleting helps on short and long lists.} This analysis uses runs on Mistral-7B, Phi-3-mini and Qwen2.5-7B that ask for four, sixteen and thirty-two records, so lists hold five to twenty-three once the manipulation
is applied. We group trials by model and by the number of records the model received; the bins
that hold at least twenty lists run from five to seventeen. In each bin we compute how much deleting the wrong record raises accuracy. Across those thirty-seven bins
the rise runs from zero to $+.455$. It is positive in thirty-six bins, from $+.047$ upward, and zero
in the remaining bin, which holds twenty-one lists. Deleting the record helps on short lists as well as on long ones.

\section{Intervals for Every Cell}
\label{sec:cells}

Table~\ref{tab:cells} gives the 95 percent interval of every share in Table~\ref{tab:changes},
resampling the 79 documents 2{,}000 times after averaging the three pairings inside a document.

\begin{table*}[!htbp]
\centering\scriptsize
\setlength{\tabcolsep}{2.5pt}
{%
\fitwidth{%
\begin{tabular}{@{}>{\raggedright\arraybackslash}p{4.6cm}ccccccc@{}}
\toprule
Change to the file & Mi & Ph & Q3 & Q7 & Ne & Q14 & PM \\
\midrule
nothing is changed & [.000,.000] & [.000,.000] & [.295,.451] & [.532,.700] & [.004,.084] & [.380,.574] & [.076,.228] \\
the total-area line is deleted & [.000,.000] & [.000,.013] & [.249,.401] & [.679,.827] & [.000,.063] & [.266,.430] & [.076,.215] \\
{}\texttt{[note]}, which says nothing, beside a line that is correct & [.000,.000] & [.000,.000] & [.321,.485] & [.464,.646] & [.013,.093] & [.409,.616] & [.063,.198] \\
\emph{verified}, beside a line that is correct, which is true & [.000,.000] & [.000,.000] & [.072,.177] & [.591,.755] & [.122,.274] & [.886,.962] & [.097,.253] \\
\emph{outdated}, beside a line that is correct, which is false & [.000,.038] & [.008,.068] & [.578,.734] & [.819,.920] & [.333,.523] & [.806,.916] & [.515,.709] \\
\texttt{[outdated, recompute from the other records]} & [.118,.266] & [.110,.262] & [.789,.924] & [.949,.996] & [.878,.975] & [1.000,1.000] & [.747,.899] \\
a sentence forbidding the value and asking for the division & [.135,.304] & [.148,.304] & [.882,.966] & [.987,1.000] & [.966,1.000] & [1.000,1.000] & [.793,.924] \\
an editor's sentence giving the reason, asking for nothing & [.000,.021] & [.004,.042] & [.224,.380] & [.595,.747] & [.494,.671] & [.979,1.000] & [.422,.629] \\
one line is out of date, without saying which, recompute from the others & [.046,.143] & [.152,.283] & [.384,.553] & [.848,.945] & [.139,.287] & [.937,.987] & [.916,.979] \\
the density line is out of date, recompute it from the others & [.574,.755] & [.122,.291] & [.857,.970] & [1.000,1.000] & [.831,.954] & [.979,1.000] & [.831,.949] \\
do not use the density line & [.000,.051] & [.013,.095] & [.633,.797] & [.620,.785] & [.038,.146] & [.949,1.000] & [.677,.854] \\
work the answer out from the population and land-area lines & [.006,.082] & [.051,.165] & [.930,.987] & [.589,.791] & [.278,.468] & [.778,.911] & [.741,.899] \\
both of those sentences, one after the other & [.544,.741] & [.165,.335] & [1.000,1.000] & [1.000,1.000] & [.943,1.000] & [1.000,1.000] & [.949,1.000] \\
the line stays, with no number after it & [.667,.810] & [.283,.447] & [.895,.975] & [.920,.987] & [.916,.992] & [1.000,1.000] & [.793,.928] \\
the whole line is taken out & [.603,.759] & [.388,.578] & [.932,.996] & [.932,.992] & [.907,.983] & [.966,1.000] & [.844,.962] \\
the correct value is written in & [1.000,1.000] & [1.000,1.000] & [.890,.970] & [.882,.954] & [.975,1.000] & [.979,1.000] & [1.000,1.000] \\
the model names a field and we delete the one it names & [.000,.059] & [.122,.266] & [.675,.827] & [.473,.637] & [.654,.797] & [.966,.996] & [.118,.270] \\
\midrule
\multicolumn{8}{@{}l}{\emph{university records}}\\
\quad nothing is changed & [.019,.148] & [.130,.324] & [.194,.407] & [.222,.435] & [.046,.204] & [.111,.315] & [.120,.324] \\
\quad the endowment line, which no question uses, is deleted & [.019,.167] & [.093,.287] & [.130,.306] & [.296,.519] & [.046,.204] & [.130,.343] & [.102,.306] \\
\quad the same note beside the total & [.056,.213] & [.417,.667] & [.083,.222] & [.315,.528] & [.093,.287] & [.472,.704] & [.204,.444] \\
\quad the total line is taken out & [.620,.824] & [.796,.954] & [.565,.769] & [.870,1.000] & [.833,.963] & [.870,1.000] & [.898,1.000] \\
\bottomrule
\end{tabular}}}
\caption{Document bootstrap intervals for every cell of Table~\ref{tab:changes}, in the same row
and column order.}
\label{tab:cells}
\end{table*}

\end{document}